\documentclass[reprint,aps,pra,longbibliography,floatfix]{revtex4-2}
\usepackage[T1]{fontenc}
\usepackage[utf8]{inputenc}
\usepackage{graphicx}
\usepackage{amsmath,amssymb,amsthm}
\usepackage{array}[=2016-10-06]
\usepackage{siunitx}
\usepackage{hyperref}
\usepackage{orcidlink}
\usepackage{xcolor}
\usepackage{xurl}
\renewcommand{\topfraction}{0.95}
\renewcommand{\dbltopfraction}{0.95}
\renewcommand{\textfraction}{0.05}
\renewcommand{\floatpagefraction}{0.8}
\renewcommand{\dblfloatpagefraction}{0.8}
\renewcommand{\bibfont}{\footnotesize}
\usepackage{tikz}
\usetikzlibrary{calc,arrows.meta,decorations.pathmorphing,positioning}
\hypersetup{colorlinks=true,linkcolor=blue,citecolor=blue,urlcolor=blue}
\usepackage{pgfplots}
\usepackage{booktabs}
\pgfplotsset{compat=1.18}

\pgfplotstableread[col sep=space]{
year crude ngl share
1965 30.39296301 1.39894397 4.40031475
1966 33.06061832 1.50031110 4.34106120
1967 35.45816834 1.64549301 4.43485347
1968 38.63947919 1.77881967 4.40102558
1969 41.74254844 1.90611301 4.36694494
1970 45.82837456 2.24640898 4.67273862
1971 48.46136579 2.32387870 4.57589350
1972 51.05365785 2.50020733 4.66858428
1973 55.93634809 2.61545031 4.46690005
1974 56.03692124 2.63416197 4.48971081
1975 53.19246428 2.61829784 4.69138521
1976 57.78997934 2.65020841 4.38484476
1977 60.03670686 2.70362000 4.30922205
1978 60.57596772 2.74638634 4.33715136
1979 63.10924607 2.95816995 4.47750211
1980 59.93559844 3.00649158 4.77659954
1981 56.25540303 3.23786567 5.44240674
1982 53.91594094 3.32174782 5.80342759
1983 53.31469253 3.27714658 5.79084658
1984 54.06092900 3.57923767 6.20962409
1985 53.69717079 3.64745407 6.36058581
1986 56.39384149 3.78197541 6.28487589
1987 56.37753366 4.02882095 6.66953167
1988 58.59278995 4.24770935 6.75950924
1989 59.57298283 4.21855694 6.61303513
1990 60.62811888 4.39376389 6.75736183
1991 60.32656123 4.53894396 6.99746953
1992 60.99533231 4.70867576 7.16649699
1993 60.95429878 4.93784874 7.49383489
1994 61.84559545 5.03132686 7.52326317
1995 62.63636165 5.20464329 7.67182517
1996 64.02681960 5.45126076 7.84601522
1997 65.58446767 5.66568314 7.95181916
1998 67.18874933 5.82561552 7.97872519
1999 65.46943366 6.04540373 8.45335590
2000 68.44048934 6.11228413 8.19860059
2001 68.50382825 6.27052903 8.38593505
2002 67.54882452 6.44137639 8.70571551
2003 70.80049016 6.35104572 8.23191094
2004 74.15951072 6.66965346 8.25154328
2005 74.96815234 6.83425715 8.35459150
2006 75.57337644 6.89611035 8.36201439
2007 75.37987676 6.97088907 8.46487462
2008 75.95040475 7.07857958 8.52543197
2009 73.97006199 7.42937491 9.12705935
2010 75.29176789 7.91909873 9.51690452
2011 75.60284512 8.40293105 10.00280152
2012 77.40095910 8.75452938 10.16131361
2013 77.69040302 8.83465885 10.21052012
2014 79.08431483 9.60463444 10.82957293
2015 81.67043884 10.02457478 10.93251899
2016 81.55683700 10.51952430 11.42478281
2017 81.79795522 10.77253440 11.63711507
2018 83.60340950 11.39780085 11.99753225
2019 83.22470613 11.90248747 12.51218187
2020 77.06467150 11.87840269 13.35506199
2021 78.14619663 12.16922218 13.47413580
2022 81.60688564 12.82744657 13.58345664
2023 82.91647507 13.52103471 14.02051416
2024 82.92469694 14.23086015 14.64749992
2025 85.75987139 14.82968270 14.74276612
}\SvozilOilComposition

\pgfplotstableread[col sep=space]{
year oil gross net oilidx grossidx netidx grossbblidx netbblidx
1965.00000000 31.79190699 0.17981341 nan 62.60067724 62.86408767 nan 100.42077888 nan
1965.08333333 32.03133258 0.18114721 nan 63.07212440 63.33039478 nan 100.40977378 nan
1965.16666667 32.26923692 0.18247278 nan 63.54057610 63.79382272 nan 100.39901109 nan
1965.25000000 32.50560328 0.18379002 nan 64.00599939 64.25434084 nan 100.38850781 nan
1965.33333333 32.74041491 0.18509886 nan 64.46836130 64.71191849 nan 100.37828094 nan
1965.41666667 32.97365507 0.18639919 nan 64.92762889 65.16652504 nan 100.36834745 nan
1965.50000000 33.20530704 0.18769094 nan 65.38376919 65.61812983 nan 100.35872434 nan
1965.58333333 33.43535407 0.18897401 nan 65.83674926 66.06670223 nan 100.34942859 nan
1965.66666667 33.66377944 0.19024833 nan 66.28653613 66.51221158 nan 100.34047720 nan
1965.75000000 33.89056639 0.19151379 nan 66.73309684 66.95462725 nan 100.33188715 nan
1965.83333333 34.11569819 0.19277032 nan 67.17639845 67.39391858 nan 100.32367543 nan
1965.91666667 34.33915812 0.19401782 nan 67.61640800 67.83005493 nan 100.31585904 nan
1966.00000000 34.56092942 0.19525622 nan 68.05309252 68.26300566 nan 100.30845495 nan
1966.08333333 34.77827591 0.19647055 nan 68.48106425 68.68754489 nan 100.30160584 nan
1966.16666667 34.98949897 0.19765153 nan 68.89697849 69.10042507 nan 100.29535923 nan
1966.25000000 35.19613825 0.19880756 nan 69.30386690 69.50458305 nan 100.28958945 nan
1966.33333333 35.39973337 0.19994705 nan 69.70476114 69.90295566 nan 100.28417079 nan
1966.41666667 35.60182397 0.20107839 nan 70.10269288 70.29847975 nan 100.27897756 nan
1966.50000000 35.80394970 0.20220998 nan 70.50069378 70.69409214 nan 100.27388408 nan
1966.58333333 36.00765019 0.20335022 nan 70.90179550 71.09272969 nan 100.26876464 nan
1966.66666667 36.21446508 0.20450752 nan 71.30902970 71.49732923 nan 100.26349355 nan
1966.75000000 36.42593400 0.20569027 nan 71.72542806 71.91082759 nan 100.25794513 nan
1966.83333333 36.64359659 0.20690687 nan 72.15402222 72.33616163 nan 100.25199367 nan
1966.91666667 36.86899250 0.20816573 nan 72.59784386 72.77626818 nan 100.24551349 nan
1967.00000000 37.10366135 0.20947525 nan 73.05992463 73.23408407 nan 100.23837889 nan
1967.08333333 37.34956567 0.21084560 nan 73.54412889 73.71316913 nan 100.23006948 nan
1967.16666667 37.60653160 0.21227547 nan 74.05011431 74.21306365 nan 100.22035103 nan
1967.25000000 37.87289424 0.21375603 nan 74.57460256 74.73067520 nan 100.20952709 nan
1967.33333333 38.14698866 0.21527841 nan 75.11431528 75.26291134 nan 100.19790122 nan
1967.41666667 38.42714996 0.21683378 nan 75.66597414 75.80667963 nan 100.18577697 nan
1967.50000000 38.71171323 0.21841329 nan 76.22630080 76.35888763 nan 100.17345788 nan
1967.58333333 38.99901354 0.22000809 nan 76.79201691 76.91644292 nan 100.16124751 nan
1967.66666667 39.28738599 0.22160934 nan 77.35984415 77.47625305 nan 100.14944941 nan
1967.75000000 39.57516566 0.22320820 nan 77.92650415 78.03522558 nan 100.13836713 nan
1967.83333333 39.86068763 0.22479582 nan 78.48871859 78.59026808 nan 100.12830423 nan
1967.91666667 40.14228701 0.22636335 nan 79.04320912 79.13828812 nan 100.11956425 nan
1968.00000000 40.41829886 0.22790195 nan 79.58669741 79.67619325 nan 100.11245075 nan
1968.08333333 40.68719680 0.22940332 nan 80.11617785 80.20108400 nan 100.10668037 nan
1968.16666667 40.94982849 0.23087185 nan 80.63331957 80.71449165 nan 100.10166605 nan
1968.25000000 41.20809010 0.23231769 nan 81.14185630 81.21996987 nan 100.09725580 nan
1968.33333333 41.46387784 0.23375102 nan 81.64552175 81.72107236 nan 100.09329759 nan
1968.41666667 41.71908786 0.23518200 nan 82.14804965 82.22135278 nan 100.08963944 nan
1968.50000000 41.97561636 0.23662079 nan 82.65317373 82.72436484 nan 100.08612933 nan
1968.58333333 42.23535951 0.23807756 nan 83.16462771 83.23366219 nan 100.08261527 nan
1968.66666667 42.50021350 0.23956247 nan 83.68614532 83.75279854 nan 100.07894525 nan
1968.75000000 42.77207451 0.24108569 nan 84.22146027 84.28532756 nan 100.07496726 nan
1968.83333333 43.05283872 0.24265739 nan 84.77430630 84.83480293 nan 100.07052930 nan
1968.91666667 43.34440230 0.24428772 nan 85.34841712 85.40477834 nan 100.06547938 nan
1969.00000000 43.64866145 0.24598685 nan 85.94752647 85.99880747 nan 100.05966548 nan
1969.08333333 43.97587467 0.24780942 nan 86.59183412 86.63599298 nan 100.05187344 nan
1969.16666667 44.33097312 0.24978163 nan 87.29104992 87.32549076 nan 100.04141531 nan
1969.25000000 44.70786198 0.25187096 nan 88.03317268 88.05593435 nan 100.02892843 nan
1969.33333333 45.10044642 0.25404489 nan 88.80620124 88.81595730 nan 100.01505011 nan
1969.41666667 45.50263162 0.25627092 nan 89.59813441 89.59419313 nan 100.00041770 nan
1969.50000000 45.90832274 0.25851653 nan 90.39697102 90.37927539 nan 99.98566850 nan
1969.58333333 46.31142496 0.26074921 nan 91.19070988 91.15983761 nan 99.97143984 nan
1969.66666667 46.70584345 0.26293645 nan 91.96734981 91.92451333 nan 99.95836906 nan
1969.75000000 47.08548338 0.26504574 nan 92.71488964 92.66193608 nan 99.94709348 nan
1969.83333333 47.44424993 0.26704456 nan 93.42132819 93.36073941 nan 99.93825043 nan
1969.91666667 47.77604825 0.26890041 nan 94.07466427 94.00955685 nan 99.93247722 nan
1970.00000000 48.07478354 0.27058077 nan 94.66289672 94.59702193 nan 99.93041119 nan
1970.08333333 48.34609956 0.27211565 nan 95.19713856 95.13362637 nan 99.93178041 nan
1970.16666667 48.60127827 0.27356488 nan 95.69960479 95.64028787 nan 99.93556592 nan
1970.25000000 48.84268207 0.27494068 nan 96.17494719 96.12127897 nan 99.94128444 nan
1970.33333333 49.07267338 0.27625528 nan 96.62781754 96.58087221 nan 99.94845273 nan
1970.41666667 49.29361463 0.27752089 nan 97.06286763 97.02334013 nan 99.95658754 nan
1970.50000000 49.50786823 0.27874974 nan 97.48474922 97.45295527 nan 99.96520559 nan
1970.58333333 49.71779659 0.27995405 nan 97.89811409 97.87399017 nan 99.97382365 nan
1970.66666667 49.92576214 0.28114604 nan 98.30761403 98.29071737 nan 99.98195846 nan
1970.75000000 50.13412728 0.28233792 nan 98.71790081 98.70740941 nan 99.98912675 nan
1970.83333333 50.34525445 0.28354193 nan 99.13362622 99.12833884 nan 99.99484527 nan
1970.91666667 50.56150604 0.28477028 nan 99.55944202 99.55777819 nan 99.99863078 nan
1971.00000000 50.78524449 0.28603519 0.27922309 100.00000000 100.00000000 100.00000000 100.00000000 100.00000000
1971.08333333 51.00884611 0.28729331 0.28000539 100.44028857 100.43984846 100.28016879 99.99899790 99.99017809
1971.16666667 51.22488387 0.28850372 0.28089580 100.86568329 100.86301802 100.59905922 99.99622740 99.98175247
1971.25000000 51.43601509 0.28968230 0.28188777 101.28141669 101.27505660 100.95432078 99.99204218 99.97461978
1971.33333333 51.64489714 0.29084490 0.28297474 101.69272130 101.68151213 101.34360293 99.98679591 99.96867668
1971.41666667 51.85418737 0.29200741 0.28415014 102.10482964 102.08793253 101.76455514 99.98084228 99.96381983
1971.50000000 52.06654312 0.29318568 0.28540740 102.52297422 102.49986573 102.21482690 99.97453497 99.95994586
1971.58333333 52.28462174 0.29439559 0.28673997 102.95238757 102.92285967 102.69206768 99.96822765 99.95695144
1971.66666667 52.51108058 0.29565301 0.28814127 103.39830222 103.36246225 103.19392695 99.96227402 99.95473321
1971.75000000 52.74857700 0.29697380 0.28960476 103.86595069 103.82422141 103.71805419 99.95702775 99.95318783
1971.83333333 52.99976834 0.29837384 0.29112386 104.36056550 104.31368508 104.26209887 99.95284253 99.95221194
1971.91666667 53.26731195 0.29986900 0.29269200 104.88737917 104.83640118 104.82371046 99.95007203 99.95170219
1972.00000000 53.55386518 0.30147513 0.29430264 105.45162422 105.39791764 105.40053844 99.94906993 99.95155524
1972.08333333 53.90023617 0.30342537 0.29621042 106.13365498 106.07973457 106.08378301 99.95042096 99.95348138
1972.16666667 54.33111072 0.30586041 0.29859409 106.98207967 106.93104342 106.93746381 99.95418133 99.95883203
1972.25000000 54.82496268 0.30865751 0.30133326 107.95451165 107.90892912 107.91845950 99.95991196 99.96696557
1972.33333333 55.36026589 0.31169391 0.30430751 109.00856429 108.97047659 108.98364872 99.96717377 99.97724038
1972.41666667 55.91549421 0.31484685 0.30739645 110.10185098 110.07277077 110.08991010 99.97552768 99.98901482
1972.50000000 56.46912147 0.31799360 0.31047967 111.19198507 111.17289657 111.19412230 99.98453461 100.00164727
1972.58333333 56.99962153 0.32101139 0.31343675 112.23657994 112.22793893 112.25316397 99.99375548 100.01449611
1972.66666667 57.48546823 0.32377748 0.31614731 113.19324896 113.19498278 113.22391374 100.00275122 100.02691970
1972.75000000 57.90513542 0.32616911 0.31849093 114.01960551 114.03111303 114.06325026 100.01108274 100.03827642
1972.83333333 58.23709695 0.32806352 0.32034721 114.67326294 114.69341461 114.72805219 100.01831096 100.04792464
1972.91666667 58.45982666 0.32933797 0.32159575 115.11183464 115.13897246 115.17519815 100.02399680 100.05522274
1973.00000000 58.55179840 0.32986971 0.32211613 115.29293398 115.32487150 115.36156680 100.02770119 100.05952908
1973.08333333 58.57046142 0.32998456 0.32222782 115.32968289 115.36502360 115.40156568 100.03023536 100.06206917
1973.16666667 58.58760288 0.33009010 0.32233045 115.36343572 115.40192064 115.43832019 100.03268590 100.06448410
1973.25000000 58.60320346 0.33018620 0.32242389 115.39415445 115.43551756 115.47178577 100.03502673 100.06675561
1973.33333333 58.61724386 0.33027273 0.32250803 115.42180106 115.46576930 115.50191786 100.03723180 100.06886547
1973.41666667 58.62970476 0.33034956 0.32258273 115.44633752 115.49263078 115.52867188 100.03927506 100.07079544
1973.50000000 58.64056686 0.33041657 0.32264788 115.46772581 115.51605694 115.55200329 100.04113043 100.07252727
1973.58333333 58.64981084 0.33047362 0.32270334 115.48592792 115.53600272 115.57186751 100.04277186 100.07404271
1973.66666667 58.65741740 0.33052059 0.32274900 115.50090581 115.55242306 115.58821998 100.04417329 100.07532353
1973.75000000 58.66336723 0.33055734 0.32278473 115.51262147 115.56527287 115.60101614 100.04530866 100.07635148
1973.83333333 58.66764101 0.33058376 0.32281041 115.52103687 115.57450711 115.61021143 100.04615190 100.07710831
1973.91666667 58.67021944 0.33059970 0.32282590 115.52611400 115.58008070 115.61576129 100.04667696 100.07757579
1974.00000000 58.67108321 0.33060504 0.32283110 115.52781482 115.58194857 115.61762114 100.04685777 100.07773567
1974.08333333 58.61480374 0.33027864 0.32250570 115.41699628 115.46783741 115.50108377 100.04390888 100.07261019
1974.16666667 58.45920757 0.32937625 0.32160606 115.11061561 115.15235361 115.17889223 100.03575608 100.05843973
1974.25000000 58.22415804 0.32801306 0.32024704 114.64778525 114.67577171 114.69217734 100.02344016 100.03703330
1974.33333333 57.92951848 0.32630427 0.31854348 114.06761760 114.07836622 114.08206995 100.00800188 100.01019988
1974.41666667 57.59515224 0.32436508 0.31661023 113.40922511 113.40041167 113.38970089 99.99048204 99.97974847
1974.50000000 57.24092266 0.32231069 0.31456213 112.71172019 112.68218260 112.65620099 99.97192141 99.94748807
1974.58333333 56.88669309 0.32025630 0.31251403 112.01421526 111.96395353 111.92270109 99.95336079 99.91522767
1974.66666667 56.55232685 0.31831711 0.31058077 111.35582277 111.28599899 111.23033202 99.93584094 99.88477627
1974.75000000 56.25768729 0.31660832 0.30887721 110.77565512 110.68859350 110.62022463 99.92040267 99.85794285
1974.83333333 56.02263776 0.31524513 0.30751819 110.31282476 110.21201159 110.13350974 99.90808674 99.83653642
1974.91666667 55.86704159 0.31434274 0.30661856 110.00644409 109.89652779 109.81131820 99.89993394 99.82236596
1975.00000000 55.81076212 0.31401634 0.30629316 109.89562555 109.78241663 109.69478083 99.89698506 99.81724048
1975.08333333 55.88228651 0.31442247 0.30668961 110.03646250 109.92440279 109.83676528 99.89798620 99.81810470
1975.16666667 56.08254128 0.31555939 0.30779933 110.43077935 110.32187854 110.23419727 99.90075409 99.82049403
1975.25000000 56.39004884 0.31730490 0.30950287 111.03628505 110.93211983 110.84429476 99.90493536 99.82410344
1975.33333333 56.78333157 0.31953678 0.31168075 111.81068859 111.71240261 111.62427573 99.91017667 99.82862791
1975.41666667 57.24091188 0.32213283 0.31421354 112.71169895 112.62000282 112.53135813 99.91612467 99.83376243
1975.50000000 57.74131217 0.32497086 0.31698176 113.69702508 113.61219641 113.52275995 99.92242602 99.83920196
1975.58333333 58.26305483 0.32792864 0.31986596 114.72437598 114.64625931 114.55569915 99.92872737 99.84464149
1975.66666667 58.78466227 0.33088398 0.32274669 115.75146060 115.67946749 115.58739369 99.93467538 99.84977601
1975.75000000 59.28465688 0.33371467 0.32550449 116.73598793 116.66909687 116.57506155 99.93991669 99.85430048
1975.83333333 59.74156106 0.33629850 0.32801990 117.63566694 117.57242340 117.47592068 99.94409796 99.85790989
1975.91666667 60.13389722 0.33851327 0.33017346 118.40820659 118.34672303 118.24718907 99.94686584 99.86029922
1976.00000000 60.44018774 0.34023677 0.33184571 119.01131588 118.94927170 118.84608467 99.94786699 99.86116344
1976.08333333 60.69473372 0.34166447 0.33322985 119.51253623 119.44840572 119.34179634 99.94745259 99.86038920
1976.16666667 60.94477041 0.34306563 0.33459064 120.00487745 119.93826088 119.82914353 99.94628844 99.85818381
1976.25000000 61.18822145 0.34442873 0.33591596 120.48425102 120.41481230 120.30379010 99.94449308 99.85472330
1976.33333333 61.42301047 0.34574227 0.33719371 120.94656842 120.87403511 120.76139990 99.94218506 99.85018369
1976.41666667 61.64706112 0.34699473 0.33841179 121.38774114 121.31190444 121.19763680 99.93948293 99.84474101
1976.50000000 61.85829703 0.34817460 0.33955808 121.80368068 121.72439543 121.60816463 99.93650524 99.83857128
1976.58333333 62.05464185 0.34927037 0.34062047 122.19029853 122.10748320 121.98864727 99.93337054 99.83185053
1976.66666667 62.23401921 0.35027052 0.34158687 122.54350616 122.45714288 122.33474857 99.93019738 99.82475477
1976.75000000 62.39435275 0.35116354 0.34244515 122.85921507 122.76934960 122.64213238 99.92710432 99.81746003
1976.83333333 62.53356611 0.35193792 0.34318322 123.13333674 123.04007850 122.90646256 99.92420989 99.81014234
1976.91666667 62.64958294 0.35258214 0.34378897 123.36178267 123.26530471 123.12340296 99.92163266 99.80297772
1977.00000000 62.74032686 0.35308470 0.34425029 123.54046434 123.44100335 123.28861744 99.91949116 99.79614218
1977.08333333 62.81071540 0.35347370 0.34459929 123.67906473 123.57699832 123.41360744 99.91773914 99.78858354
1977.16666667 62.86872938 0.35379418 0.34488478 123.79329864 123.68904106 123.51585067 99.91621291 99.77941976
1977.25000000 62.91688735 0.35406007 0.34511967 123.88812535 123.78199797 123.59997546 99.91485488 99.76908206
1977.33333333 62.95770791 0.35428529 0.34531690 123.96850412 123.86073548 123.67061014 99.91360748 99.75800168
1977.41666667 62.99370962 0.35448375 0.34548938 124.03939422 123.93011999 123.73238300 99.91241311 99.74660986
1977.50000000 63.02741105 0.35466938 0.34565005 124.10575490 123.99501794 123.78992238 99.91121419 99.73533783
1977.58333333 63.06133079 0.35485610 0.34581181 124.17254543 124.06029573 123.84785659 99.90995314 99.72461682
1977.66666667 63.09798740 0.35505782 0.34598760 124.24472508 124.13081978 123.91081394 99.90857238 99.71487808
1977.75000000 63.13989945 0.35528847 0.34619035 124.32725310 124.21145651 123.98342276 99.90701431 99.70655283
1977.83333333 63.18958554 0.35556197 0.34643296 124.42508877 124.30707234 124.07031137 99.90522136 99.70007231
1977.91666667 63.24956422 0.35589223 0.34672837 124.54319134 124.42253368 124.17610807 99.90313594 99.69586776
1978.00000000 63.32235407 0.35629317 0.34708950 124.68652008 124.56270695 124.30544119 99.90070047 99.69437042
1978.08333333 63.44361731 0.35696037 0.34772122 124.92529660 124.79596519 124.53168439 99.89701407 99.69455437
1978.16666667 63.63685166 0.35802256 0.34876097 125.30578971 125.16731248 124.90405692 99.89142968 99.69507431
1978.25000000 63.88632900 0.35939338 0.35012050 125.79702951 125.64656183 125.39095553 99.88427042 99.69588237
1978.33333333 64.17632118 0.36098649 0.35171157 126.36804611 126.20352623 125.96077694 99.87585943 99.69693068
1978.41666667 64.49110005 0.36271555 0.35344594 126.98786961 126.80801868 126.58191787 99.86651982 99.69817139
1978.50000000 64.81493749 0.36449421 0.35523536 127.62553009 127.42985219 127.22277507 99.85657473 99.69955661
1978.58333333 65.13210535 0.36623613 0.35699159 128.25005767 128.03883975 127.85174527 99.84634728 99.70103849
1978.66666667 65.42687548 0.36785496 0.35862639 128.83048243 128.60479436 128.43722518 99.83616060 99.70256915
1978.75000000 65.68351976 0.36926436 0.36005151 129.33583449 129.09752902 128.94761154 99.82633782 99.70410073
1978.83333333 65.88631003 0.37037797 0.36117870 129.73514393 129.48685673 129.35130109 99.81720206 99.70558536
1978.91666667 66.01951817 0.37110946 0.36191973 129.99744085 129.74259049 129.61669055 99.80907645 99.70697518
1979.00000000 66.06741602 0.37137248 0.36218635 130.09175536 129.83454330 129.71217665 99.80228412 99.70822232
1979.08333333 66.02679633 0.37114166 0.36196640 130.01177211 129.75384764 129.63340648 99.79653805 99.70947207
1979.16666667 65.91181582 0.37048827 0.36134341 129.78536676 129.52541637 129.41028835 99.79127527 99.71086912
1979.25000000 65.73279233 0.36947089 0.36037261 129.43285591 129.16973302 129.06261087 99.78640498 99.71236469
1979.33333333 65.50004369 0.36814811 0.35910927 128.97455618 128.70728111 128.61016264 99.78183637 99.71390996
1979.41666667 65.22388774 0.36657853 0.35760864 128.43078418 128.15854419 128.07273225 99.77747864 99.71545617
1979.50000000 64.91464233 0.36482073 0.35592598 127.82185650 127.54400578 127.47010829 99.77324099 99.71695452
1979.58333333 64.58262530 0.36293331 0.35411653 127.16808976 126.88414941 126.82207937 99.76903261 99.71835621
1979.66666667 64.23815447 0.36097486 0.35223556 126.48980056 126.19945862 126.14843408 99.76476269 99.71961246
1979.75000000 63.89154769 0.35900395 0.35033831 125.80730550 125.51041694 125.46896101 99.76034044 99.72067447
1979.83333333 63.55312279 0.35707920 0.34848005 125.14092121 124.83750790 124.80344877 99.75567504 99.72149346
1979.91666667 63.23319762 0.35525918 0.34671602 124.51096428 124.20121504 124.17168596 99.75067570 99.72202063
1980.00000000 62.94209002 0.35360248 0.34510148 123.93775131 123.62202189 123.59346116 99.74525161 99.72220720
1980.08333333 62.66197927 0.35200925 0.34354101 123.38619199 123.06501649 123.03459911 99.73955181 99.71993709
1980.16666667 62.37022889 0.35035178 0.34191317 122.81171336 122.48555248 122.45160831 99.73375702 99.71341859
1980.25000000 62.06993309 0.34864689 0.34023418 122.22040813 121.88951172 121.85030304 99.72782393 99.70308940
1980.33333333 61.76418605 0.34691141 0.33852030 121.61836901 121.28277611 121.23649757 99.72170926 99.68938725
1980.41666667 61.45608197 0.34516217 0.33678774 121.01168870 120.67122752 120.61600620 99.71536970 99.67274987
1980.50000000 61.14871505 0.34341598 0.33505275 120.40645991 120.06074784 119.99464318 99.70876197 99.65361495
1980.58333333 60.84517948 0.34168968 0.33333156 119.80877534 119.45721895 119.37822280 99.70184276 99.63242023
1980.66666667 60.54856945 0.34000008 0.33164041 119.22472769 118.86652274 118.77255933 99.69456878 99.60960343
1980.75000000 60.26197916 0.33836401 0.32999553 118.66040967 118.29454108 118.18346706 99.68689673 99.58560226
1980.83333333 59.98850281 0.33679830 0.32841315 118.12191398 117.74715587 117.61676026 99.67878332 99.56085444
1980.91666667 59.73123459 0.33531976 0.32690952 117.61533333 117.23024897 117.07825320 99.67018525 99.53579770
1981.00000000 59.49326869 0.33394523 0.32550086 117.14676042 116.74970228 116.57376016 99.66105922 99.51086974
1981.08333333 59.26429922 0.33261708 0.32412707 116.69590215 116.28537139 116.08175709 99.65054537 99.48166151
1981.16666667 59.03376209 0.33127710 0.32272976 116.24195705 115.81690495 115.58132859 99.63806903 99.44459840
1981.25000000 58.80436420 0.32994123 0.32132770 115.79025520 115.34987445 115.07920195 99.62401471 99.40136981
1981.33333333 58.57881247 0.32862540 0.31993969 115.34612672 114.88985135 114.58210443 99.60876692 99.35366514
1981.41666667 58.35981379 0.32734555 0.31858451 114.91490171 114.44240714 114.09676331 99.59271015 99.30317379
1981.50000000 58.15007507 0.32611762 0.31728094 114.50191027 114.01311330 113.62990587 99.57622893 99.25158516
1981.58333333 57.95230323 0.32495754 0.31604776 114.11248250 113.60754129 113.18825938 99.55970776 99.20058866
1981.66666667 57.76920516 0.32388125 0.31490376 113.75194850 113.23126260 112.77855112 99.54353115 99.15187367
1981.75000000 57.60348777 0.32290469 0.31386772 113.42563839 112.88984870 112.40750837 99.52808361 99.10712961
1981.83333333 57.45785797 0.32204379 0.31295843 113.13888227 112.58887108 112.08185841 99.51374964 99.06804588
1981.91666667 57.33502267 0.32131448 0.31219467 112.89701023 112.33390119 111.80832850 99.50091376 99.03631187
1982.00000000 57.23768876 0.32073271 0.31159523 112.70535238 112.13051053 111.59364593 99.48996047 99.01361698
1982.08333333 57.15466587 0.32023342 0.31108843 112.54187400 111.95595208 111.41214345 99.48061730 98.99725219
1982.16666667 57.07362457 0.31974503 0.31059410 112.38229754 111.78520856 111.23510702 99.47222917 98.98312343
1982.25000000 56.99556323 0.31927375 0.31011827 112.22858883 111.62044606 111.06469371 99.46460663 98.97084255
1982.33333333 56.92148021 0.31882578 0.30966695 112.08271374 111.46383065 110.90306058 99.45756026 98.96002143
1982.41666667 56.85237387 0.31840730 0.30924618 111.94663812 111.31752841 110.75236469 99.45090063 98.95027191
1982.50000000 56.78924258 0.31802452 0.30886196 111.82232782 111.18370542 110.61476312 99.44443832 98.94120586
1982.58333333 56.73308470 0.31768363 0.30852033 111.71174869 111.06452775 110.49241291 99.43798388 98.93243514
1982.66666667 56.68489859 0.31739083 0.30822731 111.61686658 110.96216148 110.38747114 99.43134789 98.92357160
1982.75000000 56.64568261 0.31715230 0.30798892 111.53964735 110.87877269 110.30209488 99.42434091 98.91422711
1982.83333333 56.61643513 0.31697426 0.30781118 111.48205684 110.81652746 110.23844118 99.41677353 98.90401353
1982.91666667 56.59815451 0.31686289 0.30770012 111.44606091 110.77759186 110.19866711 99.40845631 98.89254270
1983.00000000 56.59183911 0.31682439 0.30766177 111.43362541 110.76413198 110.18492974 99.39919981 98.87942651
1983.08333333 56.61246593 0.31692924 0.30775972 111.47424118 110.80078638 110.22000909 99.38844426 98.86461116
1983.16666667 56.66949300 0.31721910 0.30803052 111.58653182 110.90212501 110.31699317 99.37598382 98.84842505
1983.25000000 56.75564029 0.31765698 0.30843960 111.75616237 111.05521102 110.46350103 99.36216000 98.83105326
1983.33333333 56.86362774 0.31820587 0.30895240 111.96879784 111.24710757 110.64715173 99.34731427 98.81268087
1983.41666667 56.98617529 0.31882877 0.30953433 112.21010327 111.46487782 110.85556433 99.33178815 98.79349296
1983.50000000 57.11600289 0.31948867 0.31015084 112.46574367 111.69558491 111.07635786 99.31592312 98.77367462
1983.58333333 57.24583049 0.32014858 0.31076735 112.72138407 111.92629200 111.29715140 99.30006068 98.75341092
1983.66666667 57.36837804 0.32077148 0.31134928 112.96268950 112.14406225 111.50556400 99.28454233 98.73288696
1983.75000000 57.47636549 0.32132037 0.31186208 113.17532497 112.33595880 111.68921470 99.26970955 98.71228781
1983.83333333 57.56251278 0.32175825 0.31227116 113.34495552 112.48904482 111.83572256 99.25590385 98.69179856
1983.91666667 57.61953985 0.32204811 0.31254196 113.45724616 112.59038345 111.93270664 99.24346672 98.67160429
1984.00000000 57.64016667 0.32215296 0.31263991 113.49786193 112.62703785 111.96778598 99.23273966 98.65189007
1984.08333333 57.63435161 0.32211472 0.31259357 113.48641163 112.61366883 111.95118842 99.22276301 98.63088299
1984.16666667 57.61827468 0.32200899 0.31246544 113.45475494 112.57670743 111.90530102 99.21249652 98.60725221
1984.25000000 57.59398826 0.32184929 0.31227189 113.40693314 112.52087213 111.83598177 99.20216079 98.58184603
1984.33333333 57.56354472 0.32164909 0.31202926 113.34698749 112.45088140 111.74908863 99.19197644 98.55551271
1984.41666667 57.52899643 0.32142190 0.31175392 113.27895929 112.37145371 111.65047955 99.18216406 98.52910055
1984.50000000 57.49239577 0.32118121 0.31146222 113.20688980 112.28730755 111.54601251 99.17294426 98.50345781
1984.58333333 57.45579510 0.32094052 0.31117053 113.13482032 112.20316139 111.44154547 99.16453764 98.47943278
1984.66666667 57.42124681 0.32071333 0.31089519 113.06679211 112.12373370 111.34293639 99.15716482 98.45787374
1984.75000000 57.39080327 0.32051313 0.31065256 113.00684647 112.05374297 111.25604325 99.15104638 98.43962896
1984.83333333 57.36651685 0.32035342 0.31045901 112.95902466 111.99790767 111.18672399 99.14640294 98.42554672
1984.91666667 57.35043992 0.32024770 0.31033088 112.92736797 111.96094627 111.14083660 99.14345510 98.41647531
1985.00000000 57.34462486 0.32020946 0.31028454 112.91591768 111.94757726 111.12423903 99.14242346 98.41326300
1985.08333333 57.39761710 0.32051126 0.31058416 113.02026342 112.05308951 111.23154635 99.14247087 98.41437192
1985.16666667 57.54447339 0.32134687 0.31141324 113.30943460 112.34522252 111.52847059 99.14260194 98.41743776
1985.25000000 57.76701308 0.32261157 0.31266708 113.74763214 112.78737065 111.97751515 99.14279995 98.42206913
1985.33333333 58.04705553 0.32420066 0.31424097 114.29905698 113.34292828 112.54118345 99.14304815 98.42787465
1985.41666667 58.36642010 0.32600943 0.31603022 114.92791003 113.97528978 113.18197889 99.14332982 98.43446293
1985.50000000 58.70692613 0.32793319 0.31793013 115.59839224 114.64784952 113.86240488 99.14362822 98.44144260
1985.58333333 59.05039297 0.32986722 0.31983599 116.27470453 115.32400188 114.54496485 99.14392662 98.44842227
1985.66666667 59.37864000 0.33170683 0.32164312 116.92104782 115.96714121 115.19216219 99.14420829 98.45501056
1985.75000000 59.67348655 0.33334730 0.32324680 117.50162305 116.54066190 115.76650031 99.14445649 98.46081608
1985.83333333 59.91675198 0.33468393 0.32454235 117.98063114 117.00795832 116.23048263 99.14465449 98.46544744
1985.91666667 60.09025564 0.33561202 0.32542505 118.32227303 117.33242483 116.54661256 99.14478557 98.46851328
1986.00000000 60.17581690 0.33602686 0.32579022 118.49074963 117.47745582 116.67739351 99.14483298 98.46962220
1986.08333333 60.20752672 0.33613641 0.32585355 118.55318868 117.51575447 116.70007431 99.14226764 98.46525783
1986.16666667 60.23249111 0.33622165 0.32590246 118.60234545 117.54555665 116.71758885 99.13512507 98.45313824
1986.25000000 60.25205197 0.33628744 0.32593982 118.64086227 117.56855575 116.73096815 99.12423546 98.43472372
1986.33333333 60.26755120 0.33633861 0.32596851 118.67138143 117.58644516 116.74124320 99.11042900 98.41147455
1986.41666667 60.28033070 0.33638001 0.32599141 118.69654524 117.60091825 116.74944501 99.09453586 98.38485101
1986.50000000 60.29173238 0.33641648 0.32601140 118.71899601 117.61366840 116.75660458 99.07738624 98.35631338
1986.58333333 60.30309814 0.33645286 0.32603136 118.74137605 117.62638901 116.76375291 99.05981032 98.32732195
1986.66666667 60.31576987 0.33649401 0.32605417 118.76632765 117.64077344 116.77192101 99.04263828 98.29933700
1986.75000000 60.33108948 0.33654475 0.32608270 118.79649313 117.65851510 116.78213987 99.02670032 98.27381882
1986.83333333 60.35039888 0.33660995 0.32611984 118.83451479 117.68130735 116.79544051 99.01282660 98.25222767
1986.91666667 60.37503995 0.33669443 0.32616846 118.88303494 117.71084359 116.81285392 99.00184733 98.23602386
1987.00000000 60.40635461 0.33680305 0.32623145 118.94469588 117.74881719 116.83541111 98.99459267 98.22666765
1987.08333333 60.47503490 0.33712244 0.32650046 119.07993257 117.86047811 116.93175374 98.98974194 98.22136500
1987.16666667 60.60375001 0.33779456 0.32712399 119.33338241 118.09545700 117.15506436 98.98538226 98.21636602
1987.25000000 60.78180761 0.33875724 0.32804018 119.68399133 118.43201830 117.48318527 98.98145556 98.21169725
1987.33333333 60.99851534 0.33994832 0.32918716 120.11070528 118.84842647 117.89395879 98.97790378 98.20738523
1987.41666667 61.24318083 0.34130561 0.33050305 120.59247021 119.32294595 118.36522724 98.97466884 98.20345649
1987.50000000 61.50511175 0.34276695 0.33192598 121.10823206 119.83384119 118.87483293 98.97169268 98.19993759
1987.58333333 61.77361574 0.34427017 0.33339410 121.63693678 120.35937663 119.40061817 98.96891724 98.19685506
1987.66666667 62.03800043 0.34575309 0.33484552 122.15753032 120.87781673 119.92042528 98.96628445 98.19423545
1987.75000000 62.28757349 0.34715354 0.33621838 122.64895861 121.36742592 120.41209658 98.96373623 98.19210528
1987.83333333 62.51164256 0.34840936 0.33745081 123.09016760 121.80646865 120.85347437 98.96121453 98.19049111
1987.91666667 62.69951528 0.34945837 0.33848093 123.46010324 122.17320937 121.22240097 98.95866127 98.18941947
1988.00000000 62.84049930 0.35023839 0.33924689 123.73771148 122.44591253 121.49671870 98.95601839 98.18891690
1988.08333333 62.94815379 0.35082821 0.33982938 123.94969134 122.65211648 121.70532770 98.95331884 98.18873205
1988.16666667 63.04441254 0.35135495 0.34035589 124.13923211 122.83627035 121.89389041 98.95064274 98.18859007
1988.25000000 63.13114511 0.35182901 0.34083476 124.31001513 123.00200478 122.06539263 98.94800278 98.18848228
1988.33333333 63.21022108 0.35226077 0.34127434 124.46572172 123.15295039 122.22282012 98.94541164 98.18840000
1988.41666667 63.28351002 0.35266061 0.34168295 124.61003320 123.29273780 122.36915867 98.94288201 98.18833456
1988.50000000 63.35288150 0.35303892 0.34206893 124.74663091 123.42499763 122.50739404 98.94042660 98.18827727
1988.58333333 63.42020510 0.35340608 0.34244063 124.87919618 123.55336052 122.64051202 98.93805807 98.18821945
1988.66666667 63.48735038 0.35377249 0.34280637 125.01141033 123.68145708 122.77149838 98.93578913 98.18815242
1988.75000000 63.55618691 0.35414851 0.34317450 125.14695469 123.81291793 122.90333890 98.93363246 98.18806751
1988.83333333 63.62858428 0.35454454 0.34355335 125.28951059 123.95137371 123.03901935 98.93160076 98.18795603
1988.91666667 63.70641204 0.35497097 0.34395126 125.44275936 124.10045504 123.18152552 98.92970670 98.18780930
1989.00000000 63.79153977 0.35543817 0.34437657 125.61038233 124.26379253 123.33384318 98.92796298 98.18761864
1989.08333333 63.89086950 0.35598456 0.34485571 125.80597011 124.45481395 123.50544187 98.92638806 98.18106992
1989.16666667 64.00684422 0.35662378 0.34539645 126.03433312 124.67829160 123.69910120 98.92497069 98.16334705
1989.25000000 64.13464490 0.35732909 0.34597911 126.28598236 124.92487297 123.90777208 98.92367905 98.13668845
1989.33333333 64.26945253 0.35807374 0.34658400 126.55142882 125.18520557 124.12440540 98.92248128 98.10333255
1989.41666667 64.40644812 0.35883096 0.34719144 126.82118352 125.44993687 124.34195204 98.92134557 98.06551776
1989.50000000 64.54081263 0.35957402 0.34778175 127.08575745 125.70971436 124.55336291 98.92024006 98.02548251
1989.58333333 64.66772707 0.36027615 0.34833524 127.33566162 125.95518554 124.75158888 98.91913292 97.98546522
1989.66666667 64.78237243 0.36091061 0.34883224 127.56140702 126.17699789 124.92958086 98.91799232 97.94770432
1989.75000000 64.87992969 0.36145065 0.34925305 127.75350466 126.36579891 125.08028973 98.91678641 97.91443821
1989.83333333 64.95557984 0.36186951 0.34957800 127.90246555 126.51223607 125.19666639 98.91548337 97.88790533
1989.91666667 65.00450387 0.36214044 0.34978741 127.99880068 126.60695688 125.27166174 98.91405134 97.87034409
1990.00000000 65.02188277 0.36223670 0.34986158 128.03302105 126.64060882 125.29822665 98.91245850 97.86399291
1990.08333333 65.01880590 0.36221748 0.34984672 128.02696246 126.63388728 125.29290314 98.91076993 97.86446712
1990.16666667 65.01029925 0.36216432 0.34980562 128.01021222 126.61530421 125.27818520 98.90905143 97.86577814
1990.25000000 64.99744877 0.36208402 0.34974354 127.98490866 126.58723191 125.25595171 98.90727227 97.86775863
1990.33333333 64.98134044 0.36198337 0.34966572 127.95319012 126.55204268 125.22808156 98.90540170 97.87024121
1990.41666667 64.96306019 0.36186915 0.34957741 127.91719493 126.51210884 125.19645365 98.90340898 97.87305853
1990.50000000 64.94369399 0.36174814 0.34948385 127.87906140 126.46980270 125.16294684 98.90126336 97.87604321
1990.58333333 64.92432778 0.36162713 0.34939029 127.84092788 126.42749655 125.12944004 98.89893412 97.87902789
1990.66666667 64.90604753 0.36151290 0.34930198 127.80493268 126.38756271 125.09781212 98.89639050 97.88184520
1990.75000000 64.88993920 0.36141225 0.34922416 127.77321414 126.35237349 125.06994197 98.89360175 97.88432778
1990.83333333 64.87708872 0.36133195 0.34916208 127.74791059 126.32430119 125.04770848 98.89053715 97.88630827
1990.91666667 64.86858207 0.36127880 0.34912098 127.73116035 126.30571811 125.03299054 98.88716595 97.88761930
1991.00000000 64.86550520 0.36125957 0.34910612 127.72510175 126.29899658 125.02766703 98.88345740 97.88809350
1991.08333333 64.88004718 0.36133729 0.34917878 127.75373602 126.32616746 125.05368943 98.87869802 97.88539153
1991.16666667 64.92050256 0.36155286 0.34937966 127.83339573 126.40153327 125.12563370 98.87232877 97.87769495
1991.25000000 64.98211550 0.36187992 0.34968313 127.95471629 126.51587378 125.23431547 98.86455051 97.86561783
1991.33333333 65.06013016 0.36229208 0.35006353 128.10833306 126.65996873 125.37055037 98.85556413 97.84977418
1991.41666667 65.14979069 0.36276297 0.35049521 128.28488144 126.82459789 125.52515403 98.84557052 97.83077805
1991.50000000 65.24634124 0.36326623 0.35095255 128.47499682 127.00054100 125.68894205 98.83477056 97.80924347
1991.58333333 65.34502599 0.36377548 0.35140988 128.66931458 127.17857783 125.85273008 98.82336513 97.78578448
1991.66666667 65.44108909 0.36426435 0.35184157 128.85847010 127.34948812 126.00733373 98.81155512 97.76101511
1991.75000000 65.52977468 0.36470645 0.35222197 129.03309877 127.50405164 126.14356863 98.79954140 97.73554941
1991.83333333 65.60632694 0.36507543 0.35252544 129.18383597 127.63304814 126.25225041 98.78752486 97.71000141
1991.91666667 65.66599002 0.36534490 0.35272632 129.30131710 127.72725737 126.32419468 98.77570639 97.68498515
1992.00000000 65.70400807 0.36548849 0.35279898 129.37617753 127.77745910 126.35021708 98.76428686 97.66111466
1992.08333333 65.72721854 0.36555274 0.35279350 129.42188071 127.79992131 126.34825567 98.75270881 97.63601425
1992.16666667 65.74620111 0.36560357 0.35277836 129.45925883 127.81768949 126.34283295 98.74038797 97.60743046
1992.25000000 65.76181331 0.36564367 0.35275549 129.49000043 127.83170965 126.33464117 98.72748496 97.57616070
1992.33333333 65.77491265 0.36567576 0.35272682 129.51579403 127.84292781 126.32437261 98.71416042 97.54300237
1992.41666667 65.78635666 0.36570254 0.35269428 129.53832816 127.85228997 126.31271953 98.70057501 97.50875287
1992.50000000 65.79700287 0.36572671 0.35265981 129.55929135 127.86074215 126.30037418 98.68688936 97.47420960
1992.58333333 65.80770880 0.36575099 0.35262534 129.58037213 127.86923035 126.28802884 98.67326412 97.44016996
1992.66666667 65.81933197 0.36577808 0.35259280 129.60325903 127.87870059 126.27637575 98.65985991 97.40743136
1992.75000000 65.83272990 0.36581068 0.35256413 129.62964057 127.89009888 126.26610719 98.64683739 97.37679119
1992.83333333 65.84876012 0.36585151 0.35254125 129.66120529 127.90437122 126.25791542 98.63435720 97.34904686
1992.91666667 65.86828015 0.36590326 0.35252611 129.69964171 127.92246364 126.25249270 98.62257998 97.32499578
1993.00000000 65.89214751 0.36596864 0.35252064 129.74663836 127.94532214 126.25053129 98.61166636 97.30543533
1993.08333333 65.92744349 0.36609748 0.35258189 129.81613883 127.99036488 126.27246830 98.60134042 97.28828380
1993.16666667 65.97910522 0.36632811 0.35275535 129.91786468 128.07099523 126.33458951 98.59123013 97.27111906
1993.25000000 66.04477397 0.36664601 0.35302555 130.04717145 128.18213697 126.43136014 98.58135201 97.25422790
1993.33333333 66.12209106 0.36703667 0.35337705 130.19941466 128.31871392 126.55724542 98.57172258 97.23789713
1993.41666667 66.20869776 0.36748556 0.35379439 130.36994982 128.47564985 126.70671060 98.56235835 97.22241353
1993.50000000 66.30223537 0.36797817 0.35426212 130.55413247 128.64786857 126.87422091 98.55327584 97.20806392
1993.58333333 66.40034517 0.36849997 0.35476478 130.74731812 128.83029387 127.05424157 98.54449157 97.19513508
1993.66666667 66.50066846 0.36903645 0.35528692 130.94486229 129.01784954 127.24123783 98.53602206 97.18391382
1993.75000000 66.60084653 0.36957308 0.35581308 131.14212051 129.20545939 127.42967491 98.52788382 97.17468693
1993.83333333 66.69852067 0.37009534 0.35632781 131.33444831 129.38804720 127.61401806 98.52009336 97.16774121
1993.91666667 66.79133217 0.37058872 0.35681565 131.51720119 129.56053677 127.78873250 98.51266722 97.16336346
1994.00000000 66.87692232 0.37103870 0.35726115 131.68573469 129.71785190 127.94828347 98.50562189 97.16184048
1994.08333333 66.95639147 0.37145336 0.35767701 131.84221548 129.86281892 128.09721820 98.49880391 97.16293428
1994.16666667 67.03301354 0.37185368 0.35808826 131.99309015 130.00277413 128.24450242 98.49207548 97.16595833
1994.25000000 67.10769016 0.37224449 0.35849796 132.14013409 130.13940628 128.39122908 98.48547661 97.17052657
1994.33333333 67.18132298 0.37263063 0.35890915 132.28512269 130.27440410 128.53849114 98.47904734 97.17625295
1994.41666667 67.25481363 0.37301693 0.35932488 132.42983135 130.40945633 128.68738158 98.47282768 97.18275143
1994.50000000 67.32906374 0.37340821 0.35974822 132.57603546 130.54625171 128.83899334 98.46685765 97.18963596
1994.58333333 67.40497496 0.37380931 0.36018220 132.72551041 130.68647898 128.99441940 98.46117730 97.19652049
1994.66666667 67.48344892 0.37422506 0.36062989 132.88003159 130.83182687 129.15475271 98.45582663 97.20301897
1994.75000000 67.56538726 0.37466028 0.36109433 133.04137440 130.98398412 129.32108623 98.45084567 97.20874536
1994.83333333 67.65169162 0.37511981 0.36157858 133.21131422 131.14463948 129.49451293 98.44627445 97.21331360
1994.91666667 67.74326363 0.37560848 0.36208569 133.39162646 131.31548167 129.67612578 98.44215298 97.21633764
1995.00000000 67.84100493 0.37613112 0.36261870 133.58408650 131.49819945 129.86701772 98.43852130 97.21743145
1995.08333333 67.94735640 0.37670308 0.36319044 133.79350061 131.69816194 130.07177956 98.43533381 97.21667705
1995.16666667 68.06332740 0.37733157 0.36380751 134.02185632 131.91788464 130.29277439 98.43247962 97.21450360
1995.25000000 68.18767235 0.37800916 0.36446363 134.26670096 132.15477579 130.52775368 98.42990088 97.21104576
1995.33333333 68.31914565 0.37872845 0.36515251 134.52558185 132.40624365 130.77446885 98.42753970 97.20643815
1995.41666667 68.45650168 0.37948201 0.36586789 134.79604631 132.66969648 131.03067137 98.42533821 97.20081543
1995.50000000 68.59849486 0.38026245 0.36660348 135.07564166 132.94254254 131.29411268 98.42323855 97.19431222
1995.58333333 68.74387959 0.38106234 0.36735300 135.36191521 133.22219008 131.56254421 98.42118283 97.18706319
1995.66666667 68.89141025 0.38187427 0.36811018 135.65241429 133.50604736 131.83371743 98.41911319 97.17920296
1995.75000000 69.03984126 0.38269083 0.36886874 135.94468621 133.79152263 132.10538377 98.41697174 97.17086618
1995.83333333 69.18792702 0.38350461 0.36962239 136.23627830 134.07602416 132.37529468 98.41470062 97.16218748
1995.91666667 69.33442192 0.38430818 0.37036486 136.52473787 134.35696019 132.64120160 98.41224196 97.15330152
1996.00000000 69.47808036 0.38509415 0.37108988 136.80761225 134.63173899 132.90085599 98.40953788 97.14434293
1996.08333333 69.62086442 0.38587260 0.37180248 137.08876489 134.90389389 133.15606510 98.40632851 97.13283935
1996.16666667 69.76539501 0.38665814 0.37251274 137.37335659 135.17852345 133.41043408 98.40250594 97.11691724
1996.25000000 69.91141482 0.38745006 0.37322190 137.66088068 135.45538376 133.66441124 98.39824026 97.09760948
1996.33333333 70.05866654 0.38824766 0.37393122 137.95083049 135.73423093 133.91844490 98.39370153 97.07594893
1996.41666667 70.20689284 0.38905025 0.37464195 138.24269933 136.01482104 134.17298336 98.38905983 97.05296847
1996.50000000 70.35583642 0.38985712 0.37535534 138.53598053 136.29691019 134.42847494 98.38448523 97.02970098
1996.58333333 70.50523995 0.39066759 0.37607265 138.83016741 136.58025447 134.68536793 98.38014780 97.00717932
1996.66666667 70.65484611 0.39148094 0.37679512 139.12475330 136.86460998 134.94411066 98.37621762 96.98643637
1996.75000000 70.80439760 0.39229649 0.37752400 139.41923153 137.14973282 135.20515143 98.37286476 96.96850500
1996.83333333 70.95363709 0.39311354 0.37826056 139.71309541 137.43537908 135.46893854 98.37025930 96.95441808
1996.91666667 71.10230726 0.39393139 0.37900603 140.00583826 137.72130485 135.73592032 98.36857130 96.94520849
1997.00000000 71.25015081 0.39474934 0.37976168 140.29695343 138.00726623 136.00654506 98.36797083 96.94190910
1997.08333333 71.40867363 0.39563279 0.38059109 140.60909689 138.31612675 136.30358597 98.36893819 96.94310785
1997.16666667 71.58547841 0.39662413 0.38153348 140.95723893 138.66270666 136.64109303 98.37161263 96.94642203
1997.25000000 71.77445303 0.39768815 0.38255359 141.32934428 139.03469711 137.00642976 98.37565274 96.95142856
1997.33333333 71.96948534 0.39878965 0.38361612 141.71337770 139.41978927 137.38695966 98.38071711 96.95770436
1997.41666667 72.16446322 0.39989342 0.38468578 142.09730393 139.80567428 137.77004625 98.38646432 96.96482633
1997.50000000 72.35327452 0.40096425 0.38572730 142.46908772 140.18004332 138.14305302 98.39255294 96.97237138
1997.58333333 72.52980712 0.40196693 0.38670539 142.81669380 140.53058753 138.49334348 98.39864157 96.97991644
1997.66666667 72.68794888 0.40286625 0.38758477 143.12808692 140.84499807 138.80828115 98.40438878 96.98703841
1997.75000000 72.82158766 0.40362701 0.38833015 143.39123184 141.11096611 139.07522953 98.40945315 96.99331421
1997.83333333 72.92461135 0.40421401 0.38890625 143.59409328 141.31618280 139.28155212 98.41349326 96.99832074
1997.91666667 72.99090778 0.40459202 0.38927779 143.72463600 141.44833929 139.41461244 98.41616770 97.00163492
1998.00000000 73.01436485 0.40472585 0.38940948 143.77082474 141.49512676 139.46177399 98.41713506 97.00283367
1998.08333333 72.98486026 0.40454537 0.38923295 143.71272796 141.43202878 139.39855445 98.41409955 96.99901333
1998.16666667 72.90328874 0.40404639 0.38874492 143.55210746 141.25758142 139.22377102 98.40555725 96.98831593
1998.25000000 72.78006368 0.40329261 0.38800767 143.30946797 140.99405457 138.95973647 98.39235442 96.97188691
1998.33333333 72.62559847 0.40234773 0.38708352 143.00531424 140.66371809 138.62876359 98.37533738 96.95087171
1998.41666667 72.45030649 0.40127545 0.38603476 142.66015103 140.28884186 138.25316515 98.35535241 96.92641577
1998.50000000 72.26460112 0.40013947 0.38492370 142.29448306 139.89169576 137.85525394 98.33324579 96.89966453
1998.58333333 72.07889575 0.39900349 0.38381264 141.92881510 139.49454966 137.45734272 98.30986384 96.87176342
1998.66666667 71.90360377 0.39793122 0.38276388 141.58365189 139.11967343 137.08174428 98.28605283 96.84385789
1998.75000000 71.74913856 0.39698634 0.38183973 141.27949816 138.78933695 136.75077140 98.26265905 96.81709336
1998.83333333 71.62591350 0.39623256 0.38110249 141.03685867 138.52581009 136.48673686 98.24052882 96.79261529
1998.91666667 71.54434198 0.39573358 0.38061445 140.87623817 138.35136274 136.31195343 98.22050840 96.77156911
1999.00000000 71.51483739 0.39555310 0.38043793 140.81814139 138.28826476 136.24873389 98.20344410 96.75510026
1999.08333333 71.57198228 0.39585833 0.38074588 140.93066402 138.39497759 136.35902296 98.18791117 96.74220392
1999.16666667 71.73030856 0.39670377 0.38159728 141.24242047 138.69054899 136.66393982 98.17206102 96.73088774
1999.25000000 71.97015361 0.39798400 0.38288343 141.71469357 139.13812838 137.12455891 98.15610418 96.72081592
1999.33333333 72.27185482 0.39959363 0.38449565 142.30876616 139.70086517 137.70195466 98.14025119 96.71165263
1999.41666667 72.61574959 0.40142724 0.38632525 142.98592106 140.34190875 138.35720152 98.12471259 96.70306206
1999.50000000 72.98217531 0.40337943 0.38826354 143.70744110 141.02440854 139.05137395 98.10969891 96.69470837
1999.58333333 73.35146937 0.40534479 0.39020183 144.43460912 141.71151393 139.74554637 98.09542068 96.68625575
1999.66666667 73.70396916 0.40721792 0.39203143 145.12870796 142.36637433 140.40079323 98.08208845 96.67736838
1999.75000000 74.02001207 0.40889342 0.39364366 145.75102043 142.95213915 140.97818898 98.06991275 96.66771043
1999.83333333 74.27993550 0.41026587 0.39492981 146.26282938 143.43195779 141.43880807 98.05910410 96.65694609
1999.91666667 74.46407683 0.41122987 0.39578121 146.62541764 143.76897965 141.74372493 98.04987306 96.64473954
2000.00000000 74.55277346 0.41168001 0.39608916 146.80006803 143.92635415 141.85401400 98.04243015 96.63075495
2000.08333333 74.58605575 0.41183268 0.39608801 146.86560339 143.97972635 141.85360122 98.03646890 96.61373181
2000.16666667 74.61699274 0.41197423 0.39608457 146.92652066 144.02921246 141.85237038 98.03142126 96.59300859
2000.25000000 74.64547981 0.41210425 0.39607888 146.98261387 144.07466857 141.85033273 98.02710538 96.56914789
2000.33333333 74.67141236 0.41222233 0.39607097 147.03367703 144.11595079 141.84749951 98.02333942 96.54271236
2000.41666667 74.69468579 0.41232806 0.39606087 147.07950418 144.15291520 141.84388197 98.01994153 96.51426460
2000.50000000 74.71519549 0.41242103 0.39604861 147.11988932 144.18541791 141.83949136 98.01672986 96.48436725
2000.58333333 74.73283684 0.41250082 0.39603423 147.15462649 144.21331501 141.83433891 98.01352256 96.45358293
2000.66666667 74.74750525 0.41256703 0.39601774 147.18350970 144.23646260 141.82843589 98.01013779 96.42247426
2000.75000000 74.75909611 0.41261925 0.39599920 147.20633298 144.25471678 141.82179354 98.00639370 96.39160386
2000.83333333 74.76750480 0.41265705 0.39597862 147.22289034 144.26793365 141.81442309 98.00210844 96.36153437
2000.91666667 74.77262673 0.41268004 0.39595603 147.23297581 144.27596930 141.80633581 97.99710016 96.33282840
2001.00000000 74.77435729 0.41268779 0.39593148 147.23638340 144.27867983 141.79754293 97.99118702 96.30604858
2001.08333333 74.75892829 0.41258987 0.39580495 147.20600253 144.24444460 141.75222865 97.98272281 96.27876527
2001.16666667 74.71627163 0.41231913 0.39550044 147.12200834 144.14979428 141.64317043 97.97072508 96.24881421
2001.25000000 74.65183286 0.41191015 0.39505396 146.99512350 144.00681188 141.48326943 97.95600765 96.21715611
2001.33333333 74.57105749 0.41139749 0.39450154 146.83607067 143.82758042 141.28542678 97.93938431 96.18475166
2001.41666667 74.47939106 0.41081570 0.39387919 146.65557252 143.62418292 141.06254366 97.92166887 96.15256158
2001.50000000 74.38227911 0.41019935 0.39322296 146.46435171 143.40870240 140.82752122 97.90367514 96.12154656
2001.58333333 74.28516715 0.40958300 0.39256885 146.27313089 143.19322188 140.59326060 97.88621693 96.09266730
2001.66666667 74.19350072 0.40900121 0.39195289 146.09263274 142.98982438 140.37266296 97.87010804 96.06688452
2001.75000000 74.11272535 0.40848855 0.39141110 145.93357991 142.81059292 140.17862945 97.85616227 96.04515891
2001.83333333 74.04828658 0.40807957 0.39097951 145.80669508 142.66761051 140.02406123 97.84519344 96.02845117
2001.91666667 74.00562992 0.40780883 0.39069414 145.72270089 142.57296019 139.92185945 97.83801536 96.01772202
2002.00000000 73.99020092 0.40771091 0.39059101 145.69232001 142.53872497 139.88492527 97.83544181 96.01393214
2002.08333333 74.03075964 0.40794587 0.39080778 145.77218320 142.62086828 139.96255799 97.83854661 96.01461224
2002.16666667 74.14567033 0.40861102 0.39142186 145.99845107 142.85341248 140.18248294 97.84713047 96.01651317
2002.25000000 74.32478482 0.40964680 0.39237892 146.35114109 143.21552898 140.52524031 97.86009758 96.01942590
2002.33333333 74.55795492 0.41099363 0.39362462 146.81027071 143.68638917 140.97137030 97.87635213 96.02314140
2002.41666667 74.83503245 0.41259192 0.39510462 147.35585740 144.24516447 141.50141312 97.89479829 96.02745064
2002.50000000 75.14586923 0.41438211 0.39676459 147.96791860 144.87102627 142.09590894 97.91434027 96.03214459
2002.58333333 75.48031707 0.41630461 0.39855019 148.62647178 145.54314599 142.73539797 97.93388225 96.03701422
2002.66666667 75.82822780 0.41829984 0.40040709 149.31153440 146.24069501 143.40042041 97.95232842 96.04185049
2002.75000000 76.17945322 0.42030824 0.40228094 150.00312391 146.94284476 144.07151644 97.96858297 96.04644437
2002.83333333 76.52384517 0.42227022 0.40411742 150.68125779 147.62876662 144.72922627 97.98155007 96.05058684
2002.91666667 76.85125545 0.42412620 0.40586218 151.32595347 148.27763201 145.35409008 97.99013393 96.05406885
2003.00000000 77.15153588 0.42581661 0.40746090 151.91722843 148.86861233 145.92664808 97.99323874 96.05668139
2003.08333333 77.45217693 0.42749502 0.40907418 152.50921346 149.45539674 146.50442363 97.99274362 96.05880624
2003.16666667 77.78184169 0.42932441 0.41086400 153.15834840 150.09496554 147.14542371 97.99133166 96.06093998
2003.25000000 78.13214094 0.43125933 0.41277805 153.84811421 150.77142688 147.83091394 97.98911288 96.06304568
2003.33333333 78.49468546 0.43325432 0.41476401 154.56199187 151.46888891 148.54215997 97.98619734 96.06508644
2003.41666667 78.86108602 0.43526392 0.41676958 155.28346237 152.17145978 149.26042740 97.98269508 96.06702535
2003.50000000 79.22295339 0.43724267 0.41874244 155.99600669 152.86324761 149.96698188 97.97871616 96.06882549
2003.58333333 79.57189836 0.43914513 0.42063029 156.68310581 153.52836057 150.64308902 97.97437062 96.07044995
2003.66666667 79.89953169 0.44092583 0.42238081 157.32824070 154.15090680 151.27001447 97.96976851 96.07186183
2003.75000000 80.19746417 0.44253932 0.42394169 157.91489235 154.71499443 151.82902383 97.96501988 96.07302421
2003.83333333 80.45730656 0.44394014 0.42526063 158.42654173 155.20473162 152.30138276 97.96023477 96.07390017
2003.91666667 80.67066964 0.44508284 0.42628530 158.84666983 155.60422651 152.66835686 97.95552324 96.07445282
2004.00000000 80.82916419 0.44592195 0.42696341 159.15875763 155.89758724 152.91121177 97.95099532 96.07464524
2004.08333333 80.95105193 0.44655920 0.42741881 159.39876385 156.12037216 153.07430794 97.94604798 96.06745194
2004.16666667 81.06107691 0.44713165 0.42781580 159.61541138 156.32050764 153.21648243 97.94015968 96.04753280
2004.25000000 81.16057337 0.44764694 0.42816269 159.81132746 156.50065379 153.34071578 97.93356271 96.01737903
2004.33333333 81.25087557 0.44811265 0.42846780 159.98913933 156.66347075 153.44998854 97.92648937 95.97948182
2004.41666667 81.33331774 0.44853641 0.42873946 160.15147423 156.81161867 153.54728124 97.91917197 95.93633234
2004.50000000 81.40923415 0.44892581 0.42898600 160.30095941 156.94775767 153.63557442 97.91184279 95.89042178
2004.58333333 81.47995905 0.44928848 0.42921573 160.44022209 157.07454790 153.71784863 97.90473416 95.84424134
2004.66666667 81.54682667 0.44963201 0.42943697 160.57188951 157.19464949 153.79708440 97.89807835 95.80028220
2004.75000000 81.61117128 0.44996402 0.42965806 160.69858893 157.31072256 153.87626228 97.89210767 95.76103555
2004.83333333 81.67432712 0.45029211 0.42988730 160.82294757 157.42542727 153.95836280 97.88705443 95.72899257
2004.91666667 81.73762844 0.45062390 0.43013303 160.94759267 157.54142374 154.04636651 97.88315091 95.70664445
2005.00000000 81.80240949 0.45096700 0.43040356 161.07515148 157.66137211 154.14325395 97.88062943 95.69648238
2005.08333333 81.87096434 0.45133340 0.43071086 161.21014117 157.78946945 154.25331163 97.87904665 95.69360119
2005.16666667 81.94344161 0.45172305 0.43105348 161.35285441 157.92569152 154.37601591 97.87776439 95.69135135
2005.25000000 82.01795738 0.45212543 0.43141959 161.49958163 158.06636652 154.50713207 97.87672261 95.68960749
2005.33333333 82.09262775 0.45253004 0.43179736 161.64661326 158.20782267 154.64242544 97.87586127 95.68824427
2005.41666667 82.16556881 0.45292639 0.43217497 161.79023974 158.34638816 154.77766129 97.87512035 95.68713630
2005.50000000 82.23489664 0.45330396 0.43254059 161.92675149 158.47839119 154.90860495 97.87443980 95.68615825
2005.58333333 82.29872733 0.45365226 0.43288241 162.05243897 158.60015997 155.03102170 97.87375960 95.68518475
2005.66666667 82.35517697 0.45396079 0.43318859 162.16359259 158.70802271 155.14067686 97.87301971 95.68409044
2005.75000000 82.40236165 0.45421903 0.43344732 162.25650280 158.79830759 155.23333571 97.87216010 95.68274995
2005.83333333 82.43839745 0.45441650 0.43364676 162.32746003 158.86734282 155.30476357 97.87112074 95.68103795
2005.91666667 82.46140047 0.45454268 0.43377510 162.37275472 158.91145662 155.35072573 97.86984159 95.67882905
2006.00000000 82.46948679 0.45458707 0.43382050 162.38867730 158.92697717 155.36698749 97.86826263 95.67599791
2006.08333333 82.46715085 0.45456788 0.43378296 162.38407765 158.92026559 155.35354000 97.86571987 95.66858725
2006.16666667 82.46069264 0.45451480 0.43367915 162.37136096 158.90171005 155.31636165 97.86175613 95.65364078
2006.25000000 82.45093664 0.45443462 0.43352233 162.35215065 158.87367934 155.26019860 97.85662156 95.63253462
2006.33333333 82.43870728 0.45433412 0.43332575 162.32807011 158.83854225 155.18979704 97.85056630 95.60664485
2006.41666667 82.42482902 0.45422006 0.43310267 162.30074276 158.79866758 155.10990313 97.84384048 95.57734761
2006.50000000 82.41012631 0.45409923 0.43286633 162.27179201 158.75642412 155.02526305 97.83669426 95.54601898
2006.58333333 82.39542360 0.45397840 0.43263000 162.24284125 158.71418065 154.94062297 97.82937776 95.51403507
2006.66666667 82.38154534 0.45386435 0.43240691 162.21551391 158.67430598 154.86072906 97.82214114 95.48277200
2006.75000000 82.36931598 0.45376384 0.43221034 162.19143337 158.63916889 154.79032750 97.81523453 95.45360587
2006.83333333 82.35955998 0.45368366 0.43205352 162.17222306 158.61113818 154.73416445 97.80890807 95.42791279
2006.91666667 82.35310177 0.45363059 0.43194971 162.15950637 158.59258264 154.69698610 97.80341192 95.40706885
2007.00000000 82.35076583 0.45361139 0.43191216 162.15490672 158.58587106 154.68353861 97.79899620 95.39245018
2007.08333333 82.36411041 0.45368178 0.43197438 162.18118320 158.61047926 154.70582163 97.79552405 95.38212976
2007.16666667 82.40100424 0.45387638 0.43214640 162.25382996 158.67851369 154.76742764 97.79260484 95.37311515
2007.25000000 82.45673747 0.45417036 0.43240625 162.36357292 158.78128912 154.86049204 97.79010806 95.36518434
2007.33333333 82.52660026 0.45453886 0.43273199 162.50113805 158.91012028 154.97715022 97.78790322 95.35811529
2007.41666667 82.60588274 0.45495705 0.43310165 162.65725128 159.05632193 155.10953760 97.78585980 95.35168600
2007.50000000 82.68987508 0.45540008 0.43349326 162.82263856 159.21120884 155.24978958 97.78384732 95.34567443
2007.58333333 82.77386742 0.45584311 0.43388488 162.98802585 159.36609574 155.39004156 97.78173525 95.33985855
2007.66666667 82.85314990 0.45626130 0.43425453 163.14413908 159.51229740 155.52242894 97.77939312 95.33401635
2007.75000000 82.92301269 0.45662980 0.43458027 163.28170421 159.64112856 155.63908712 97.77669040 95.32792580
2007.83333333 82.97874592 0.45692377 0.43484013 163.39144717 159.74390398 155.73215152 97.77349660 95.32136487
2007.91666667 83.01563975 0.45711838 0.43501215 163.46409392 159.81193841 155.79375753 97.76968122 95.31411155
2008.00000000 83.02898433 0.45718876 0.43507436 163.49037041 159.83654661 155.81604055 97.76511376 95.30594381
2008.08333333 82.99692148 0.45698912 0.43489477 163.42723622 159.76675018 155.75172007 97.75741992 95.29728928
2008.16666667 82.90827711 0.45643717 0.43439823 163.25268874 159.57378356 155.57389283 97.74480141 95.28863879
2008.25000000 82.77436754 0.45560337 0.43364815 162.98901064 159.28228080 155.30526021 97.72799168 95.27986506
2008.33333333 82.60650907 0.45455818 0.43270790 162.65848457 158.91687593 154.96852353 97.70772420 95.27084083
2008.41666667 82.41601799 0.45337207 0.43164088 162.28339318 158.50220299 154.58638416 97.68473244 95.26143882
2008.50000000 82.21421061 0.45211550 0.43051047 161.88601914 158.06289601 154.18154344 97.65974985 95.25153178
2008.58333333 82.01240324 0.45085893 0.42938006 161.48864510 157.62358903 153.77670272 97.63350990 95.24099243
2008.66666667 81.82191216 0.44967282 0.42831304 161.11355371 157.20891609 153.39456335 97.60674605 95.22969350
2008.75000000 81.65405369 0.44862763 0.42737279 160.78302764 156.84351122 153.05782668 97.58019177 95.21750774
2008.83333333 81.52014412 0.44779383 0.42662271 160.51934954 156.55200846 152.78919405 97.55458052 95.20430786
2008.91666667 81.43149975 0.44724188 0.42612618 160.34480206 156.35904185 152.61136682 97.53064577 95.18996661
2009.00000000 81.39943690 0.44704223 0.42594658 160.28166787 156.28924541 152.54704633 97.50912097 95.17435672
2009.08333333 81.42804470 0.44718306 0.42607236 160.33799880 156.33847948 152.59209313 97.48875170 95.15524909
2009.16666667 81.50803959 0.44757676 0.42642351 160.49551481 156.47611993 152.71785447 97.46793529 95.13106004
2009.25000000 81.63067878 0.44818016 0.42696076 160.73700068 156.68707413 152.91026169 97.44688288 95.10263043
2009.33333333 81.78721950 0.44895010 0.42764481 161.04524123 156.95624944 153.15524618 97.42580557 95.07080110
2009.41666667 81.96891896 0.44984340 0.42843639 161.40302127 157.26855321 153.43873931 97.40491451 95.03641289
2009.50000000 82.16703440 0.45081689 0.42929621 161.79312558 157.60889282 153.74667243 97.38442081 95.00030666
2009.58333333 82.37282301 0.45182740 0.43018499 162.19833899 157.96217561 154.06497693 97.36453559 94.96332324
2009.66666667 82.57754204 0.45283177 0.43106345 162.60144628 158.31330897 154.37958418 97.34546998 94.92630349
2009.75000000 82.77244869 0.45378681 0.43189230 162.98523226 158.64720025 154.67642553 97.32743509 94.89008825
2009.83333333 82.94880019 0.45464937 0.43263226 163.33248175 158.94875680 154.94143237 97.31064207 94.85551837
2009.91666667 83.09785375 0.45537627 0.43324404 163.62597953 159.20288601 155.16053606 97.29530201 94.82343469
2010.00000000 83.21086661 0.45592434 0.43368838 163.84851042 159.39449521 155.31966797 97.28162606 94.79467807
2010.08333333 83.29649014 0.45633634 0.43400775 164.01710965 159.53853402 155.43404671 97.26930800 94.76729682
2010.16666667 83.37076852 0.45669170 0.43427775 164.16336941 159.66277120 155.53074400 97.25783045 94.73909298
2010.25000000 83.43604813 0.45700226 0.43450874 164.29190993 159.77134287 155.61347080 97.24708780 94.71053791
2010.33333333 83.49467539 0.45727983 0.43471109 164.40735145 159.86838515 155.68593812 97.23697443 94.68210299
2010.41666667 83.54899669 0.45753626 0.43489515 164.51431420 159.95803418 155.75185695 97.22738472 94.65425960
2010.50000000 83.60135842 0.45778337 0.43507129 164.61741842 160.04442607 155.81493828 97.21821306 94.62747912
2010.58333333 83.65410698 0.45803300 0.43524986 164.72128434 160.13169694 155.87889310 97.20935382 94.60223291
2010.66666667 83.70958877 0.45829697 0.43544124 164.83053220 160.22398293 155.94743239 97.20070139 94.57899236
2010.75000000 83.77015019 0.45858711 0.43565578 164.94978222 160.32542015 156.02426716 97.19215015 94.55822884
2010.83333333 83.83813763 0.45891527 0.43590385 165.08365465 160.44014472 156.11310839 97.18359448 94.54041373
2010.91666667 83.91589749 0.45929326 0.43619580 165.23676972 160.57229277 156.21766708 97.17492876 94.52601840
2011.00000000 84.00577617 0.45973291 0.43654200 165.41374766 160.72600043 156.34165421 97.16604738 94.51551423
2011.08333333 84.12533063 0.46033146 0.43706147 165.64915946 160.93525586 156.52769519 97.15645995 94.50784482
2011.16666667 84.28474786 0.46114717 0.43783049 165.96306408 161.22043554 156.80310909 97.14596744 94.50147257
2011.25000000 84.47531929 0.46213349 0.43879531 166.33831370 161.56525812 157.14864739 97.13490127 94.49614705
2011.33333333 84.68833637 0.46324383 0.43990219 166.75776049 161.95344223 157.54506157 97.12359287 94.49161781
2011.41666667 84.91509052 0.46443163 0.44109738 167.20425662 162.36870650 157.97310310 97.11237366 94.48763441
2011.50000000 85.14687319 0.46565032 0.44232714 167.66065429 162.79476955 158.41352347 97.10157506 94.48394641
2011.58333333 85.37497581 0.46685333 0.44353771 168.10980565 163.21535004 158.84707415 97.09152849 94.48030338
2011.66666667 85.59068982 0.46799409 0.44467536 168.53456291 163.61416657 159.25450662 97.08256538 94.47645487
2011.75000000 85.78530666 0.46902602 0.44568633 168.91777822 163.97493780 159.61657236 97.07501716 94.47215044
2011.83333333 85.95011775 0.46990256 0.44651688 169.24230377 164.28138234 159.91402285 97.06921523 94.46713965
2011.91666667 86.07641454 0.47057713 0.44711326 169.49099174 164.51721883 160.12760956 97.06549103 94.46117207
2012.00000000 86.15548847 0.47100317 0.44742173 169.64669430 164.66616591 160.23808398 97.06417599 94.45399725
2012.08333333 86.20290603 0.47126175 0.44755243 169.74006308 164.75656740 160.28489121 97.06419971 94.44341096
2012.16666667 86.24124983 0.47147150 0.44765508 169.81556493 164.82989543 160.32165407 97.06426528 94.42809400
2012.25000000 86.27233547 0.47164216 0.44773532 169.87677491 164.88956107 160.35039056 97.06436435 94.40912355
2012.33333333 86.29797854 0.47178351 0.44779878 169.92726805 164.93897542 160.37311870 97.06448852 94.38757677
2012.41666667 86.31999463 0.47190528 0.44785110 169.97061940 164.98154956 160.39185649 97.06462945 94.36453082
2012.50000000 86.34019933 0.47201725 0.44789791 170.01040401 165.02069456 160.40862194 97.06477874 94.34106287
2012.58333333 86.36040826 0.47212917 0.44794485 170.05019691 165.05982151 160.42543308 97.06492803 94.31825008
2012.66666667 86.38243699 0.47225079 0.44799756 170.09357315 165.10234148 160.44430790 97.06506895 94.29716961
2012.75000000 86.40810112 0.47239187 0.44806166 170.14410777 165.15166557 160.46726442 97.06519313 94.27889863
2012.83333333 86.43921624 0.47256218 0.44814279 170.20537582 165.21120486 160.49632064 97.06529220 94.26451429
2012.91666667 86.47759796 0.47277146 0.44824659 170.28095234 165.28437042 160.53349459 97.06535777 94.25509377
2013.00000000 86.52506187 0.47302947 0.44837869 170.37441237 165.37457333 160.58080427 97.06538149 94.25171423
2013.08333333 86.59582691 0.47340399 0.44865895 170.51375410 165.50550825 160.68117624 97.06278451 94.25582885
2013.16666667 86.70016998 0.47394337 0.44918244 170.71921352 165.69407952 160.86865743 97.05557505 94.26732924
2013.25000000 86.83399361 0.47462823 0.44991760 170.98272241 165.93351281 161.13194637 97.04462530 94.28495021
2013.33333333 86.99320034 0.47543920 0.45083288 171.29621255 166.21703379 161.45974163 97.03080749 94.30742656
2013.41666667 87.17369270 0.47635690 0.45189672 171.65161569 166.53786811 161.84074175 97.01499382 94.33349309
2013.50000000 87.37137321 0.47736195 0.45307757 172.04086362 166.88924145 162.26364527 96.99805650 94.36188461
2013.58333333 87.58214441 0.47843498 0.45434386 172.45588810 167.26437946 162.71715076 96.98086775 94.39133592
2013.66666667 87.80190883 0.47955660 0.45566404 172.88862091 167.65650781 163.18995675 96.96429976 94.42058182
2013.75000000 88.02656899 0.48070745 0.45700656 173.33099382 168.05885217 163.67076179 96.94922475 94.44835712
2013.83333333 88.25202743 0.48186814 0.45833986 173.77493860 168.46463819 164.14826444 96.93651494 94.47339662
2013.91666667 88.47418668 0.48301930 0.45963238 174.21238702 168.86709154 164.61116325 96.92704252 94.49443513
2014.00000000 88.68894927 0.48414155 0.46085256 174.63527086 169.25943788 165.04815675 96.92167971 94.51020744
2014.08333333 88.91999276 0.48537994 0.46215176 175.09021303 169.69239025 165.51344481 96.91898228 94.52302384
2014.16666667 89.18720111 0.48685042 0.46366189 175.61636653 170.20647842 166.05427760 96.91684733 94.53589012
2014.25000000 89.48078640 0.48848990 0.46532229 176.19445825 170.77965314 166.64892913 96.91515910 94.54858433
2014.33333333 89.79096075 0.49023532 0.46707231 176.80521508 171.38986518 167.27567343 96.91380184 94.56088456
2014.41666667 90.10793625 0.49202361 0.46885127 177.42936389 172.01506533 167.91278451 96.91265977 94.57256886
2014.50000000 90.42192501 0.49379171 0.47059851 178.04763158 172.63320433 168.53853639 96.91161713 94.58341530
2014.58333333 90.72313912 0.49547654 0.47225337 178.64074503 173.22223296 169.13120309 96.91055817 94.59320196
2014.66666667 91.00179070 0.49701503 0.47375519 179.18943113 173.76010199 169.66905864 96.90936711 94.60170689
2014.75000000 91.24809183 0.49834412 0.47504330 179.67441675 174.22476218 170.13037704 96.90792819 94.60870816
2014.83333333 91.45225463 0.49940074 0.47605703 180.07642879 174.59416431 170.49343233 96.90612566 94.61398385
2014.91666667 91.60449119 0.50012182 0.47673573 180.37619413 174.84625913 170.73649851 96.90384374 94.61731201
2015.00000000 91.69501362 0.50044429 0.47701872 180.55443966 174.95899742 170.83784961 96.90096668 94.61847071
2015.08333333 91.74717066 0.50053648 0.47707675 180.65714084 174.99122511 170.85863154 96.89388525 94.61248329
2015.16666667 91.79163405 0.50061087 0.47712254 180.74469262 175.01723410 170.87502866 96.87986803 94.59590779
2015.25000000 91.82960034 0.50067068 0.47715840 180.81945113 175.03814409 170.88787263 96.86011595 94.57082436
2015.33333333 91.86226611 0.50071911 0.47718666 180.88377251 175.05507477 170.89799514 96.83582992 94.53931316
2015.41666667 91.89082792 0.50075936 0.47720965 180.94001288 175.06914583 170.90622786 96.80821087 94.50345433
2015.50000000 91.91648234 0.50079463 0.47722969 180.99052838 175.08147697 170.91340247 96.77845972 94.46532803
2015.58333333 91.94042593 0.50082813 0.47724909 181.03767513 175.09318788 170.92035065 96.74777740 94.42701440
2015.66666667 91.96385526 0.50086305 0.47727018 181.08380926 175.10539826 170.92790406 96.71736484 94.39059360
2015.75000000 91.98796690 0.50090261 0.47729528 181.13128690 175.11922781 170.93689439 96.68842295 94.35814577
2015.83333333 92.01395741 0.50095000 0.47732672 181.18246418 175.13579621 170.94815332 96.66215265 94.33175106
2015.91666667 92.04302335 0.50100843 0.47736681 181.23969723 175.15622316 170.96251252 96.63975489 94.31348964
2016.00000000 92.07636130 0.50108110 0.47741788 181.30534218 175.18162836 170.98080366 96.62243056 94.30544164
2016.08333333 92.11099868 0.50116697 0.47748938 181.37354581 175.21165098 171.00640779 96.60893399 94.30344845
2016.16666667 92.14377519 0.50126376 0.47758859 181.43808524 175.24548716 171.04193791 96.59701504 94.30190459
2016.25000000 92.17560582 0.50137275 0.47771462 181.50076216 175.28359204 171.08707361 96.58636800 94.30071992
2016.33333333 92.20740555 0.50149525 0.47786657 181.56337825 175.32642076 171.14149452 96.57668716 94.29980429
2016.41666667 92.24008938 0.50163257 0.47804356 181.62773519 175.37442845 171.20488022 96.56766682 94.29906754
2016.50000000 92.27457228 0.50178601 0.47824468 181.69563465 175.42807027 171.27691034 96.55900125 94.29841954
2016.58333333 92.31176925 0.50195686 0.47846905 181.76887830 175.48780135 171.35726447 96.55038474 94.29777013
2016.66666667 92.35259528 0.50214643 0.47871577 181.84926784 175.55407682 171.44562221 96.54151159 94.29702918
2016.75000000 92.39796534 0.50235602 0.47898393 181.93860493 175.62735184 171.54166319 96.53207609 94.29610653
2016.83333333 92.44879442 0.50258694 0.47927266 182.03869126 175.70808153 171.64506699 96.52177251 94.29491204
2016.91666667 92.50599752 0.50284048 0.47958105 182.15132850 175.79672104 171.75551324 96.51029516 94.29335555
2017.00000000 92.57048962 0.50311795 0.47990821 182.27831834 175.89372551 171.87268152 96.49733831 94.29134693
2017.08333333 92.67430133 0.50359567 0.48039982 182.48273148 176.06074261 172.04874418 96.48232926 94.28367379
2017.16666667 92.84005562 0.50440208 0.48116230 182.80911425 176.34266931 172.32181472 96.46513918 94.26626385
2017.25000000 93.05455598 0.50546661 0.48213586 183.23148174 176.71483471 172.67048451 96.44612820 94.24073715
2017.33333333 93.30460592 0.50671868 0.48326074 183.72384904 177.15256792 173.07334495 96.42565646 94.20871370
2017.41666667 93.57700894 0.50808773 0.48447716 184.26023126 177.63119804 173.50898742 96.40408409 94.17181355
2017.50000000 93.85856854 0.50950319 0.48572533 184.81464347 178.12605417 173.95600330 96.38177123 94.13165670
2017.58333333 94.13608822 0.51089450 0.48694548 185.36110077 178.61246540 174.39298397 96.35907800 94.08986320
2017.66666667 94.39637148 0.51219108 0.48807783 185.87361826 179.06576086 174.79852081 96.33636453 94.04805306
2017.75000000 94.62622182 0.51332238 0.48906261 186.32621103 179.46126962 175.15120520 96.31399096 94.00784631
2017.83333333 94.81244274 0.51421781 0.48984003 186.69289416 179.77432080 175.42962854 96.29231742 93.97086299
2017.91666667 94.94183775 0.51480682 0.49035032 186.94768275 179.98024351 175.61238219 96.27170405 93.93872311
2018.00000000 95.00121035 0.51501884 0.49053370 187.06459190 180.05436683 175.67805754 96.25251096 93.91304670
2018.08333333 95.02046328 0.51501608 0.49053084 187.10250238 180.05340012 175.67703402 96.23478926 93.89237075
2018.16666667 95.03826821 0.51500780 0.49052229 187.13756164 180.05050691 175.67397130 96.21816734 93.87386063
2018.25000000 95.05458204 0.51499405 0.49050808 187.16968481 180.04569755 175.66888121 96.20237130 93.85707893
2018.33333333 95.06936166 0.51497484 0.49048824 187.19878700 180.03898243 175.66177555 96.18712728 93.84158825
2018.41666667 95.08256395 0.51495021 0.49046280 187.22478331 180.03037190 175.65266613 96.17216138 93.82695116
2018.50000000 95.09414580 0.51492019 0.49043181 187.24758886 180.01987633 175.64156476 96.15719971 93.81273027
2018.58333333 95.10406411 0.51488481 0.49039528 187.26711876 180.00750609 175.62848325 96.14196839 93.79848816
2018.66666667 95.11227576 0.51484409 0.49035326 187.28328812 179.99327155 175.61343339 96.12619354 93.78378743
2018.75000000 95.11873765 0.51479807 0.49030577 187.29601206 179.97718307 175.59642702 96.10960127 93.76819066
2018.83333333 95.12340665 0.51474678 0.49025286 187.30520569 179.95925102 175.57747592 96.09191768 93.75126045
2018.91666667 95.12623967 0.51469024 0.49019454 187.31078412 179.93948576 175.55659191 96.07286891 93.73255940
2019.00000000 95.12719359 0.51462849 0.49013087 187.31266246 179.91789767 175.53378680 96.05218105 93.71165008
2019.08333333 95.00551531 0.51387998 0.48973177 187.07306870 179.65621283 175.39085644 96.02719627 93.68842695
2019.16666667 94.66911067 0.51192475 0.48870490 186.41066243 178.97265071 175.02309628 95.99639834 93.66314642
2019.25000000 94.16092493 0.50900522 0.48710683 185.41000615 177.95196167 174.45076753 95.96122580 93.63591408
2019.33333333 93.52390337 0.50536381 0.48499412 184.15566236 176.67889613 173.69413139 95.92311720 93.60683551
2019.41666667 92.80099127 0.50124292 0.48242336 182.73219357 175.23820448 172.77344907 95.88351107 93.57601628
2019.50000000 92.03513388 0.49688499 0.47945113 181.22416227 173.71463710 171.70898178 95.84384596 93.54356198
2019.58333333 91.26927650 0.49253241 0.47613398 179.71613098 172.19294440 170.52099073 95.80556041 93.50957817
2019.66666667 90.54636440 0.48842761 0.47252850 178.29266218 170.75787675 169.22973711 95.77009296 93.47417044
2019.75000000 89.90934284 0.48481301 0.46869127 177.03831839 169.49418457 167.85548214 95.73888215 93.43744437
2019.83333333 89.40115710 0.48193101 0.46467884 176.03766211 168.48661824 166.41848702 95.71336652 93.39950553
2019.91666667 89.06475246 0.48002404 0.46054781 175.37525584 167.81992815 164.93901296 95.69498461 93.36045950
2020.00000000 88.94307418 0.47933452 0.45635474 175.13566209 167.57886470 163.43732117 95.68517497 93.32041186
2020.08333333 88.95697085 0.47940736 nan 175.16302569 167.60433110 nan 95.68037839 nan
2020.16666667 88.99707305 0.47961765 nan 175.24198995 167.67785111 nan 95.67605623 nan
2020.25000000 89.06099904 0.47995304 nan 175.36786508 167.79510589 nan 95.67217786 nan
2020.33333333 89.14636710 0.48040118 nan 175.53596127 167.95177665 nan 95.66871268 nan
2020.41666667 89.25079550 0.48094970 nan 175.74158872 168.14354457 nan 95.66563005 nan
2020.50000000 89.37190252 0.48158626 nan 175.98005763 168.36609084 nan 95.66289936 nan
2020.58333333 89.50730642 0.48229851 nan 176.24667819 168.61509663 nan 95.66048998 nan
2020.66666667 89.65462549 0.48307408 nan 176.53676061 168.88624315 nan 95.65837129 nan
2020.75000000 89.81147799 0.48390063 nan 176.84561508 169.17521157 nan 95.65651268 nan
2020.83333333 89.97548219 0.48476581 nan 177.16855180 169.47768309 nan 95.65488352 nan
2020.91666667 90.14425638 0.48565725 nan 177.50088098 169.78933889 nan 95.65345319 nan
2021.00000000 90.31541881 0.48656261 nan 177.83791280 170.10586015 nan 95.65219107 nan
2021.08333333 90.52346395 0.48767417 nan 178.24756947 170.49446799 nan 95.65112323 nan
2021.16666667 90.79641014 0.48914687 nan 178.78502122 171.00933667 nan 95.65026541 nan
2021.25000000 91.12216148 0.49091240 nan 179.42645033 171.62657711 nan 95.64957150 nan
2021.33333333 91.48862207 0.49290241 nan 180.14803905 172.32230025 nan 95.64899542 nan
2021.41666667 91.88369602 0.49504858 nan 180.92596963 173.07261702 nan 95.64849104 nan
2021.50000000 92.29528743 0.49728258 nan 181.73642434 173.85363834 nan 95.64801228 nan
2021.58333333 92.71130040 0.49953607 nan 182.55558544 174.64147513 nan 95.64751303 nan
2021.66666667 93.11963903 0.50174072 nan 183.35963519 175.41223834 nan 95.64694719 nan
2021.75000000 93.50820742 0.50382821 nan 184.12475584 176.14203888 nan 95.64626865 nan
2021.83333333 93.86490968 0.50573020 nan 184.82712966 176.80698768 nan 95.64543132 nan
2021.91666667 94.17764992 0.50737835 nan 185.44293891 177.38319567 nan 95.64438908 nan
2022.00000000 94.43433222 0.50870435 nan 185.94836585 177.84677378 nan 95.64309585 nan
2022.08333333 94.65576138 0.50983426 nan 186.38437666 178.24179890 nan 95.64000468 nan
2022.16666667 94.87021873 0.51093461 nan 186.80665945 178.62649024 nan 95.63384257 nan
2022.25000000 95.07682321 0.51199776 nan 187.21347936 178.99817228 nan 95.62497437 nan
2022.33333333 95.27469377 0.51301603 nan 187.60310150 179.35416947 nan 95.61376490 nan
2022.41666667 95.46294934 0.51398179 nan 187.97379101 179.69180626 nan 95.60057902 nan
2022.50000000 95.64070887 0.51488738 nan 188.32381301 180.00840711 nan 95.58578154 nan
2022.58333333 95.80709129 0.51572515 nan 188.65143262 180.30129647 nan 95.56973731 nan
2022.66666667 95.96121555 0.51648744 nan 188.95491499 180.56779881 nan 95.55281116 nan
2022.75000000 96.10220059 0.51716660 nan 189.23252523 180.80523858 nan 95.53536793 nan
2022.83333333 96.22916535 0.51775498 nan 189.48252847 181.01094023 nan 95.51777245 nan
2022.91666667 96.34122876 0.51824492 nan 189.70318984 181.18222821 nan 95.50038956 nan
2023.00000000 96.43750978 0.51862878 nan 189.89277446 181.31642700 nan 95.48358410 nan
2023.08333333 96.51810241 0.51892540 nan 190.05146746 181.42012842 nan 95.46524976 nan
2023.16666667 96.58556025 0.51916651 nan 190.18429707 181.50442187 nan 95.44359095 nan
2023.25000000 96.64269163 0.51936375 nan 190.29679309 181.57337810 nan 95.41943850 nan
2023.33333333 96.69230487 0.51952876 nan 190.39448534 181.63106790 nan 95.39362326 nan
2023.41666667 96.73720831 0.51967319 nan 190.48290361 181.68156202 nan 95.36697608 nan
2023.50000000 96.78021026 0.51980869 nan 190.56757772 181.72893124 nan 95.34032779 nan
2023.58333333 96.82411906 0.51994688 nan 190.65403747 181.77724633 nan 95.31450925 nan
2023.66666667 96.87174302 0.52009943 nan 190.74781267 181.83057805 nan 95.29035130 nan
2023.75000000 96.92589048 0.52027797 nan 190.85443313 181.89299718 nan 95.26868479 nan
2023.83333333 96.98936976 0.52049415 nan 190.97942865 181.96857448 nan 95.25034056 nan
2023.91666667 97.06498919 0.52075961 nan 191.12832904 182.06138072 nan 95.23614945 nan
2024.00000000 97.15555709 0.52108599 nan 191.30666410 182.17548668 nan 95.22694232 nan
2024.08333333 97.27578893 0.52158084 nan 191.54340972 182.34848887 nan 95.22063770 nan
2024.16666667 97.43647175 0.52233008 nan 191.85980638 182.61043045 nan 95.21463195 nan
2024.25000000 97.63452123 0.52331296 nan 192.24978083 182.95405217 nan 95.20897258 nan
2024.33333333 97.86685305 0.52450871 nan 192.70725983 183.37209474 nan 95.20370713 nan
2024.41666667 98.13038291 0.52589657 nan 193.22617011 183.85729890 nan 95.19888313 nan
2024.50000000 98.42202648 0.52745576 nan 193.80043843 184.40240537 nan 95.19454812 nan
2024.58333333 98.73869944 0.52916554 nan 194.42399152 185.00015487 nan 95.19074962 nan
2024.66666667 99.07731748 0.53100512 nan 195.09075614 185.64328814 nan 95.18753517 nan
2024.75000000 99.43479629 0.53295376 nan 195.79465903 186.32454590 nan 95.18495230 nan
2024.83333333 99.80805153 0.53499068 nan 196.52962694 187.03666889 nan 95.18304855 nan
2024.91666667 100.19399891 0.53709513 nan 197.28958661 187.77239782 nan 95.18187144 nan
2025.00000000 100.58955410 0.53924633 nan 198.06846479 188.52447344 nan 95.18146851 nan
}\SvozilOilSeries

\pgfplotstableread[col sep=space]{
year oil gross net oilidx grossidx netidx grossbblidx netbblidx
1965 31.79190699 0.17981341 nan 62.60067724 62.86408767 nan 100.42077888 nan
1966 34.56092942 0.19525622 nan 68.05309252 68.26300566 nan 100.30845495 nan
1967 37.10366135 0.20947525 nan 73.05992463 73.23408407 nan 100.23837889 nan
1968 40.41829886 0.22790195 nan 79.58669741 79.67619325 nan 100.11245075 nan
1969 43.64866145 0.24598685 nan 85.94752647 85.99880747 nan 100.05966548 nan
1970 48.07478354 0.27058077 nan 94.66289672 94.59702193 nan 99.93041119 nan
1971 50.78524449 0.28603519 0.27922309 100.00000000 100.00000000 100.00000000 100.00000000 100.00000000
1972 53.55386518 0.30147513 0.29430264 105.45162422 105.39791764 105.40053844 99.94906993 99.95155524
1973 58.55179840 0.32986971 0.32211613 115.29293398 115.32487150 115.36156680 100.02770119 100.05952908
1974 58.67108321 0.33060504 0.32283110 115.52781482 115.58194857 115.61762114 100.04685777 100.07773567
1975 55.81076212 0.31401634 0.30629316 109.89562555 109.78241663 109.69478083 99.89698506 99.81724048
1976 60.44018774 0.34023677 0.33184571 119.01131588 118.94927170 118.84608467 99.94786699 99.86116344
1977 62.74032686 0.35308470 0.34425029 123.54046434 123.44100335 123.28861744 99.91949116 99.79614218
1978 63.32235407 0.35629317 0.34708950 124.68652008 124.56270695 124.30544119 99.90070047 99.69437042
1979 66.06741602 0.37137248 0.36218635 130.09175536 129.83454330 129.71217665 99.80228412 99.70822232
1980 62.94209002 0.35360248 0.34510148 123.93775131 123.62202189 123.59346116 99.74525161 99.72220720
1981 59.49326869 0.33394523 0.32550086 117.14676042 116.74970228 116.57376016 99.66105922 99.51086974
1982 57.23768876 0.32073271 0.31159523 112.70535238 112.13051053 111.59364593 99.48996047 99.01361698
1983 56.59183911 0.31682439 0.30766177 111.43362541 110.76413198 110.18492974 99.39919981 98.87942651
1984 57.64016667 0.32215296 0.31263991 113.49786193 112.62703785 111.96778598 99.23273966 98.65189007
1985 57.34462486 0.32020946 0.31028454 112.91591768 111.94757726 111.12423903 99.14242346 98.41326300
1986 60.17581690 0.33602686 0.32579022 118.49074963 117.47745582 116.67739351 99.14483298 98.46962220
1987 60.40635461 0.33680305 0.32623145 118.94469588 117.74881719 116.83541111 98.99459267 98.22666765
1988 62.84049930 0.35023839 0.33924689 123.73771148 122.44591253 121.49671870 98.95601839 98.18891690
1989 63.79153977 0.35543817 0.34437657 125.61038233 124.26379253 123.33384318 98.92796298 98.18761864
1990 65.02188277 0.36223670 0.34986158 128.03302105 126.64060882 125.29822665 98.91245850 97.86399291
1991 64.86550520 0.36125957 0.34910612 127.72510175 126.29899658 125.02766703 98.88345740 97.88809350
1992 65.70400807 0.36548849 0.35279898 129.37617753 127.77745910 126.35021708 98.76428686 97.66111466
1993 65.89214751 0.36596864 0.35252064 129.74663836 127.94532214 126.25053129 98.61166636 97.30543533
1994 66.87692232 0.37103870 0.35726115 131.68573469 129.71785190 127.94828347 98.50562189 97.16184048
1995 67.84100493 0.37613112 0.36261870 133.58408650 131.49819945 129.86701772 98.43852130 97.21743145
1996 69.47808036 0.38509415 0.37108988 136.80761225 134.63173899 132.90085599 98.40953788 97.14434293
1997 71.25015081 0.39474934 0.37976168 140.29695343 138.00726623 136.00654506 98.36797083 96.94190910
1998 73.01436485 0.40472585 0.38940948 143.77082474 141.49512676 139.46177399 98.41713506 97.00283367
1999 71.51483739 0.39555310 0.38043793 140.81814139 138.28826476 136.24873389 98.20344410 96.75510026
2000 74.55277346 0.41168001 0.39608916 146.80006803 143.92635415 141.85401400 98.04243015 96.63075495
2001 74.77435729 0.41268779 0.39593148 147.23638340 144.27867983 141.79754293 97.99118702 96.30604858
2002 73.99020092 0.40771091 0.39059101 145.69232001 142.53872497 139.88492527 97.83544181 96.01393214
2003 77.15153588 0.42581661 0.40746090 151.91722843 148.86861233 145.92664808 97.99323874 96.05668139
2004 80.82916419 0.44592195 0.42696341 159.15875763 155.89758724 152.91121177 97.95099532 96.07464524
2005 81.80240949 0.45096700 0.43040356 161.07515148 157.66137211 154.14325395 97.88062943 95.69648238
2006 82.46948679 0.45458707 0.43382050 162.38867730 158.92697717 155.36698749 97.86826263 95.67599791
2007 82.35076583 0.45361139 0.43191216 162.15490672 158.58587106 154.68353861 97.79899620 95.39245018
2008 83.02898433 0.45718876 0.43507436 163.49037041 159.83654661 155.81604055 97.76511376 95.30594381
2009 81.39943690 0.44704223 0.42594658 160.28166787 156.28924541 152.54704633 97.50912097 95.17435672
2010 83.21086661 0.45592434 0.43368838 163.84851042 159.39449521 155.31966797 97.28162606 94.79467807
2011 84.00577617 0.45973291 0.43654200 165.41374766 160.72600043 156.34165421 97.16604738 94.51551423
2012 86.15548847 0.47100317 0.44742173 169.64669430 164.66616591 160.23808398 97.06417599 94.45399725
2013 86.52506187 0.47302947 0.44837869 170.37441237 165.37457333 160.58080427 97.06538149 94.25171423
2014 88.68894927 0.48414155 0.46085256 174.63527086 169.25943788 165.04815675 96.92167971 94.51020744
2015 91.69501362 0.50044429 0.47701872 180.55443966 174.95899742 170.83784961 96.90096668 94.61847071
2016 92.07636130 0.50108110 0.47741788 181.30534218 175.18162836 170.98080366 96.62243056 94.30544164
2017 92.57048962 0.50311795 0.47990821 182.27831834 175.89372551 171.87268152 96.49733831 94.29134693
2018 95.00121035 0.51501884 0.49053370 187.06459190 180.05436683 175.67805754 96.25251096 93.91304670
2019 95.12719359 0.51462849 0.49013087 187.31266246 179.91789767 175.53378680 96.05218105 93.71165008
2020 88.94307418 0.47933452 0.45635474 175.13566209 167.57886470 163.43732117 95.68517497 93.32041186
2021 90.31541881 0.48656261 nan 177.83791280 170.10586015 nan 95.65219107 nan
2022 94.43433222 0.50870435 nan 185.94836585 177.84677378 nan 95.64309585 nan
2023 96.43750978 0.51862878 nan 189.89277446 181.31642700 nan 95.48358410 nan
2024 97.15555709 0.52108599 nan 191.30666410 182.17548668 nan 95.22694232 nan
2025 100.58955410 0.53924633 nan 198.06846479 188.52447344 nan 95.18146851 nan
}\SvozilOilAnnual

\pgfplotstableread[col sep=space]{
year population oilpc grosspc netpc
1965 3334533703 0.009534138750 53.9246042137 nan
1966 3404041125 0.010152911834 57.3601223075 nan
1967 3473412880 0.010682191445 60.3081913679 nan
1968 3545187251 0.011400892534 64.2848829991 nan
1969 3619491580 0.012059334988 67.9617132844 nan
1970 3694683794 0.013011880372 73.2351624202 nan
1971 3769847865 0.013471430760 75.8744639974 74.0674692803
1972 3844917680 0.013928481605 78.4087345847 76.5432879922
1973 3920805042 0.014933616381 84.1331581854 82.1556106762
1974 3996416096 0.014680924559 82.7253803825 80.7801509300
1975 4070735278 0.013710241101 77.1399558772 75.2427108895
1976 4144246378 0.014584120303 82.0985867251 80.0738375059
1977 4217863796 0.014874905852 83.7117367305 81.6172131308
1978 4292097502 0.014753242218 83.0114345009 80.8671040042
1979 4368539528 0.015123456157 85.0106712257 82.9078795416
1980 4447606236 0.014151902547 79.5039986937 77.5926339100
1981 4528777306 0.013136717633 73.7384962051 71.8738931833
1982 4612673421 0.012408788469 69.5329335515 67.5519810318
1983 4697327574 0.012047667151 67.4477958067 65.4971921217
1984 4782175519 0.012053126541 67.3653562129 65.3760849285
1985 4868943466 0.011777632100 65.7656970515 63.7272823505
1986 4958072838 0.012136936843 67.7736835185 65.7090436578
1987 5049746398 0.011962255101 66.6970223563 64.6035306526
1988 5141992542 0.012221040538 68.1133609050 65.9757653395
1989 5234431732 0.012186908348 67.9038696910 65.7906314800
1990 5327803110 0.012204257820 67.9898813159 65.6671378650
1991 5418735892 0.011970597293 66.6686063152 64.4257486164
1992 5505989816 0.011933187359 66.3801614521 64.0754874812
1993 5591544797 0.011784247449 65.4503636429 63.0453029662
1994 5675551256 0.011783335099 65.3749181977 62.9473923817
1995 5758878982 0.011780244930 65.3132529271 62.9668902780
1996 5842055734 0.011892745212 65.9175746898 63.5204275478
1997 5924787816 0.012025772572 66.6267473300 64.0970935635
1998 6007066690 0.012154745172 67.3749552048 64.8252293667
1999 6089006340 0.011744910975 64.9618465464 62.4794761044
2000 6171702994 0.012079773368 66.7044437092 64.1782605053
2001 6254936460 0.011954455136 65.9779348673 63.2990414494
2002 6337730342 0.011674558072 64.3307438535 61.6294779070
2003 6420361634 0.012016696298 66.3228392142 63.4638546079
2004 6503377772 0.012428797315 68.5677457819 65.6525619217
2005 6586970132 0.012418821985 68.4634953716 65.3416592953
2006 6671452016 0.012361549868 68.1391507935 65.0263996085
2007 6757308781 0.012186917677 67.1290015201 63.9177772781
2008 6844457662 0.012130834674 66.7969306192 63.5659370087
2009 6932766416 0.011741263446 64.4825178228 61.4396263086
2010 7021732148 0.011850475760 64.9304660758 61.7637313110
2011 7110923766 0.011813623509 64.6516443704 61.3903360031
2012 7201202484 0.011964041931 65.4061839209 62.1315303831
2013 7291793585 0.011866087659 64.8714836888 61.4908636535
2014 7381616244 0.012014841511 65.5874719241 62.4324740778
2015 7470491872 0.012274294008 66.9894703652 63.8537237360
2016 7558554526 0.012181742023 66.2932436327 63.1625905768
2017 7645617954 0.012107653060 65.8047456923 62.7690549938
2018 7729902780 0.012290091228 66.6268202735 63.4592331012
2019 7811293698 0.012178161169 65.8826198751 62.7464392055
2020 7887001292 0.011277172513 60.7752553574 57.8616286488
2021 7954448392 0.011354076909 61.1686178206 nan
2022 8021407192 0.011772788734 63.4183427177 nan
2023 8091734930 0.011918026309 64.0936441813 nan
2024 8161972572 0.011903440772 63.8431442601 nan
2025 8231613070 0.012219907963 65.5091928964 nan
}\SvozilOilPerCapita

\begin{document}
\title{From 1965--2025 Barrels Outrun Mass-Based Energy Equivalents, \\But Both Keep Growing}
\author{Karl Svozil \orcidlink{0000-0001-6554-2802}}
\affiliation{Institute for Theoretical Physics, TU Wien,
Wiedner Hauptstra{\ss}e 8-10/136, 1040 Vienna, Austria}
\email{karl.svozil@tuwien.ac.at}
\begin{abstract}
World oil production reaches new highs both in barrels and in a mass-based energy equivalent. Although the energy equivalent per barrel has declined, the total continues to grow.
\end{abstract}
\maketitle

\section{Main finding and scope}
Global oil production sets a new record in 2025 in both volume and reported mass expressed as a standardized energy equivalent. Using the 2026 Energy Institute (EI) edition for every year, volume rises 5.88\% and the daily equivalent 4.70\% above 2018. The equivalent already exceeds 2018 in 2023 and 2024; 2025 extends the record to 100.59~million barrels per day (Mb/d) and 0.53925~exajoules per day (EJ/day). We compare with 2018 because it has the largest gross and net-equivalent daily rates within the common production-and-return window, 1971--2020. Barrel volume first exceeds its 2018 level in 2019. The total daily mass-based energy equivalent has therefore reached new highs despite the decline per barrel.

\textbf{Scope and assumptions.} We assign the same energy content to each reported tonne, so this equivalent tracks mass rather than measured changes in heating value. We then subtract an investment estimate based on joint oil-and-gas returns, allocating inputs to oil in proportion to its assumed output energy. The result tests the historical mass-based series and gives explicit conditions for the years without return data. It does not measure oil-only net energy.

We examine two possible reasons why rising barrel output might coexist with falling energy supply: changes in the stream mix and higher energy requirements for production. The reported natural gas liquids (NGLs) share describes changes in composition; return data and break-even calculations test the investment adjustment under the stated allocation.

\section{Sources, conversions, and time basis}
\subsection{Production and source verification}
We take 1965--2025 world production from the EI 2026 narrow-format dataset, selecting \texttt{Total World} and the variables \texttt{oilprod\_kbd}, \texttt{oilprod\_mt}, \texttt{oilprod\_crudecond\_kbd}, and \texttt{oilprod\_ngl\_kbd} \citep{ei2026}. Matching entries in the EI Excel workbook provide a check on data selection and units. The workbook contains an oil-consumption exajoule series, but no corresponding oil-production exajoule series; Eq.~\eqref{eq:standard} is our conversion of the production mass series. Oil comprises crude oil, tight oil, oil sands, condensates, and gas-plant liquids; biofuels, synthetic liquids from other sources, and refinery processing gain are excluded \citep{eiMethod2026}. Refinery processing gain records a change in product volume, not additional oil extracted.

Table~\ref{tab:annual} in Appendix~\ref{app:annual} lists the complete annual production and standardized-equivalent series. The reproducibility archive retains the source files and their cryptographic checksums. All years are recalculated from EI 2026, rather than appending 2025 to an older series. A separate comparison with the 2025 release \citep{ei2025,owidEI2025} quantifies the effect of revisions. That earlier extract is preserved in the versioned Our World in Data mirror.

\subsection{Energy equivalent and daily rates}
Let $q_y$ be reported volume in million barrels per day (Mb/d), $M_y$ annual mass in million tonnes (Mt), and $D_y$ the actual number of days in year $y$. Define
\begin{equation}
 G_y^{\rm std}=0.041868M_y\quad\mathrm{EJ},\qquad
 g_y^{\rm std}=G_y^{\rm std}/D_y\quad\mathrm{EJ/day}.
 \label{eq:standard}
\end{equation}
Equation~\eqref{eq:standard} defines a standardized mass-based equivalent rather than measured global heat content. Here EJ means exajoule ($10^{18}$ joules). The factor assigns 41.868 gigajoules (GJ) to each reported tonne. The International Energy Agency (IEA) defines one tonne of oil equivalent (toe) as 41.868~GJ and uses net calorific values in energy balances \citep{ieaBalance,ieaGlossary}. This is a lower-heating-value convention; assigning it to each physical tonne is an assumption, not a claim that one tonne of every oil stream equals one toe. EI's conversion appendix likewise specifies lower heating values \citep{eiGuide2026}.

Throughout, \emph{gross energy} means before subtraction of production-energy inputs. It does not mean higher heating value (HHV). Lower heating value (LHV) excludes heat recovered by condensing combustion water, whereas HHV includes it. The word \emph{net} in net calorific value concerns that heat, while net supply below concerns production inputs.

The equivalent per barrel is
\begin{equation}
 h_y^{\rm std}=\frac{1000G_y^{\rm std}}{q_yD_y}
 \quad\mathrm{GJ/barrel}.
 \label{eq:perbarrel}
\end{equation}
The unit factor is $10^9/10^6=10^3$: one EJ per million barrels equals $10^3$~GJ/barrel. Peak comparisons use daily rates to remove leap-year effects; annual totals remain in the appendix. Relative plots use $100X_y/X_{1971}$. Curves in Figs.~\ref{fig:relative} and \ref{fig:absolute} interpolate annual observations with a piecewise cubic Hermite interpolating polynomial (PCHIP); all extrema and quoted results use the unsmoothed annual rows.

\subsection{What mass and volume can establish}
The per-barrel equivalent in Eq.~\eqref{eq:perbarrel} is proportional to tonnes per barrel. Its decline therefore records a lower reported mass per barrel, without establishing a change in energy per tonne. Between 1971 and 2025, barrels per tonne rise from approximately 7.43 to 7.81 and the assigned equivalent per barrel falls by 4.82\%.

Let $k_y$ be the actual worldwide mean mass-specific heating value on a consistent LHV basis, and $k_0=41.868$~GJ/t the imposed conversion. The chemical-energy rate implied by the reported mass would be
\begin{equation}
 e_y^{\rm chem}=g_y^{\rm std}\frac{k_y}{k_0}.
 \label{eq:physical}
\end{equation}
From Eq.~\eqref{eq:physical}, 2025 exceeds 2018 in chemical-energy rate if $k_{2025}/k_{2018}>0.9551$. Reversing that ranking therefore requires a fall exceeding 4.49\% in mean heating value per tonne. The standardized decline per barrel measures a change in reported tonnes per barrel, not a change in $k_y$. The source supplies no measured global trajectory for $k_y$. Establishing a record in actual chemical energy would also require comparisons with every other year.

Reported mass can depend on assumptions used to convert volume into tonnes. The downloaded EI methodology does not specify how each national mass series is constructed. National mass--volume ratios do vary: United States barrels per tonne rise from 8.152 in 2005 to 8.640 in 2025 (archived source-reconciliation record). National ratios can change with stream mix, conversion conventions, and revisions; the world ratio also changes with country mix. Even fixed component conversion factors can produce a changing aggregate when component shares change. The reported mass--volume trend alone cannot identify changes in the heating value of individual streams.

A fixed value per tonne also misses differences in mass-specific heating values among streams. EI's illustrative lower heating values are 49.40~GJ/t for ethane and 46.15~GJ/t for liquefied petroleum gas (LPG), both above 41.868~GJ/t \citep{eiGuide2026}. If a shift toward these streams raises the mean heating value per tonne, actual energy grows faster than the fixed-factor equivalent. This can partly offset the effect of falling mass per barrel. Quantifying the global correction requires component masses and heating values.

\section{Composition evidence and sensitivity}
For non-overlapping stream flows $V_i$ and heating values per volume $h_i$, let
\begin{equation}
 V=\sum_iV_i,\quad s_i=V_i/V,\quad
 G=V\bar h,\quad \bar h=\sum_i s_ih_i.
\end{equation}
Then
\begin{equation}
 \frac{\dot G}{G}=\frac{\dot V}{V}+\frac{\dot{\bar h}}{\bar h},\qquad
 \dot{\bar h}=\sum_i\dot s_ih_i+\sum_i s_i\dot h_i.
 \label{eq:composition}
\end{equation}
Here $G$ denotes actual chemical-energy flow in an analytical identity; it is distinct from the standardized statistical equivalent $G_y^{\rm std}$. The first sum is the contribution from changing stream shares; the second is the contribution from changes in each stream's heating value. EI reports the volume shares but not annual global heating values for these streams.

\begin{table}[t]
\caption{Reported world stream volumes in Mb/d and the NGL share. All years use EI 2026.}\label{tab:streams}
\begin{ruledtabular}\begin{tabular}{rrrr}
Year & Crude + condensate & NGL & Share (\%)\\
1971 & 48.46 & 2.32 & 4.58 \\
2005 & 74.97 & 6.83 & 8.35 \\
2018 & 83.60 & 11.40 & 12.00 \\
2020 & 77.06 & 11.88 & 13.36 \\
2024 & 82.92 & 14.23 & 14.65 \\
2025 & 85.76 & 14.83 & 14.74 \\
\end{tabular}\end{ruledtabular}\end{table}

\begin{figure}[!t]\centering
\resizebox{\linewidth}{!}{% BEGIN embedded figure: composition
\begin{tikzpicture}
\begin{axis}[width=8cm,height=4.6cm,xmin=1965,xmax=2025,ymin=0,ymax=17,
xtick={1970,1980,1990,2000,2010,2020},ytick={0,4,8,12,16},
xticklabel style={/pgf/number format/1000 sep={}},tick label style={font=\footnotesize},label style={font=\small},xlabel={Year},
ylabel={NGL share of reported oil volume (\%)},axis lines=box,axis line style={line width=0.4pt},grid=major,grid style={draw=gray!55,dashed,line width=0.2pt}]
\addplot[blue!65!black,thick,mark=*,mark size=0.7pt]table[x=year,y=share]{\SvozilOilComposition};
\end{axis}\end{tikzpicture}
% END embedded figure: composition
}
\caption{Observed NGL share of world oil volume (EI 2026). Dots are annual observations; connecting segments guide the eye.}\label{fig:composition}
\end{figure}
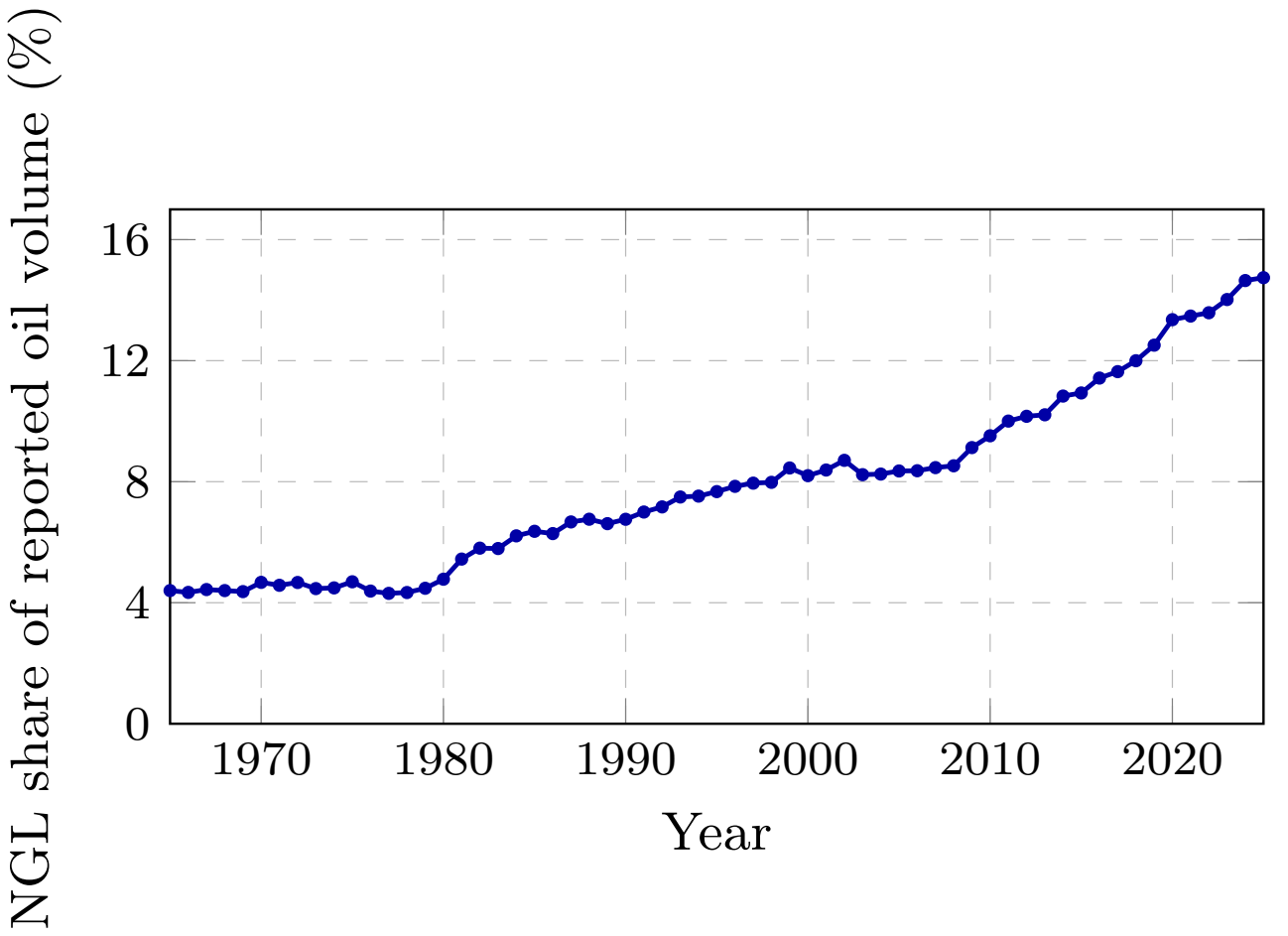

Table~\ref{tab:streams} lists selected stream volumes, and Fig.~\ref{fig:composition} shows the annual composition trajectory. The NGL share grows from 4.58\% in 1971 to 12.00\% in 2018 and 14.74\% in 2025. Let $s_L$ be the NGL volume share, with fixed per-barrel heating values $h_C$ for crude plus condensate and $h_L$ for NGLs. Between years $a$ and $b$, the share effect is exactly
\begin{equation}
 \Delta\bar h_{\rm share}=(s_{L,b}-s_{L,a})(h_L-h_C).
 \label{eq:shareeffect}
\end{equation}
For 2018--2025, the observed share increment is 0.02745, so the composition term is $0.02745(h_L-h_C)$. An illustrative ratio $h_L/h_C=0.70$ lowers the mixture's per-barrel value by about 0.85\% relative to 2018. For context, the United States Energy Information Administration (EIA) lists higher-heating-value factors of 3.841 and 4.353~million British thermal units (Btu) per barrel for propane and normal butane \citep{eiaHeat2026}. Dividing by an illustrative crude reference of 5.8~million Btu per barrel gives 0.66 and 0.75. Thus 0.70 represents a plausible propane--butane-rich mixture, rather than an estimated world NGL average. Because these illustrative factors use HHV, this example is kept separate from the LHV-based series. Its effect is not added to the mass-based result, which already incorporates changes in mass per barrel.

\textbf{Small margins and source revisions.}\quad
Table~\ref{tab:vintages} reports edition-specific annual totals and daily rates; the following comparisons distinguish leap-year effects from revisions. In the 2025 edition, the 2024 daily equivalent exceeds 2018 by 0.876\% and 2023 by 0.352\%; annual totals give 1.153\% and 0.627\%. The 2026 edition revises those daily margins to 1.178\% and 0.474\%. Its 2025 daily value exceeds 2018 by 4.704\% and revised 2024 by 3.485\%.

A source revision can reverse a close ranking. If the later estimate is $1+m$ times the earlier one, a downward revision of the later value alone exceeding $m/(1+m)$ reverses it. This threshold is 1.16\% for revised 2024 versus 2018 and 4.49\% for 2025 versus 2018. These cutoffs are sensitivity calculations, not estimates of the probability of a revision.

\begin{table}[tb]\centering\small\setlength{\tabcolsep}{2.8pt}
\caption{Daily-rate and vintage comparisons. Growth rates use daily equivalents; each comparison uses one edition for both years.}\label{tab:vintages}
\begin{ruledtabular}\begin{tabular}{llrrrr}
Edition & Year & \shortstack{Annual\\(EJ)} & \shortstack{Daily\\(EJ/day)} & \shortstack{Above\\2018 (\%)} & \shortstack{Above prev.\\year (\%)}\\
2025 & 2018 & 188.02 & 0.51514 & 0.000 & 2.394 \\
2025 & 2023 & 189.01 & 0.51783 & 0.522 & 1.979 \\
2025 & 2024 & 190.19 & 0.51965 & 0.876 & 0.352 \\
2026 & 2018 & 187.98 & 0.51502 & 0.000 & 2.365 \\
2026 & 2023 & 189.30 & 0.51863 & 0.701 & 1.951 \\
2026 & 2024 & 190.72 & 0.52109 & 1.178 & 0.474 \\
2026 & 2025 & 196.82 & 0.53925 & 4.704 & 3.485 \\
\end{tabular}\end{ruledtabular}\end{table}

\section{Energy-return accounting and the investment-adjusted equivalent}
\begin{figure*}[!t]\centering
\resizebox{0.93\linewidth}{!}{% BEGIN embedded figure: energy-peak
% Analytical illustration only: no historical data or calendar dates.
\begin{tikzpicture}
\begin{axis}[
 name=left,width=7.5cm,height=5.7cm,
 xmin=1,xmax=30,ymin=0,ymax=1.05,
 xtick={1,5,10,20,30},ytick={0,0.25,0.5,0.75,1},
 axis lines=left,grid=major,grid style={gray!15},
 tick label style={font=\footnotesize},label style={font=\small},
 title style={font=\small},xlabel={Energy return $R=G/I$},
 ylabel={Net fraction $N/G$},title={(a) Smooth net-energy fraction}]
\addplot[blue!65!black,very thick,domain=1:30,samples=180] {1-1/x};
\addplot[only marks,mark=*,mark size=1.6pt,blue!65!black]
 coordinates {(2,0.5) (5,0.8) (10,0.9) (20,0.95)};
\end{axis}
\begin{axis}[
 at={(left.east)},anchor=west,xshift=2.0cm,width=7.5cm,height=5.7cm,
 xmin=0,xmax=4,ymin=0.85,ymax=1.21,
 xtick={0,1,2,3,4},ytick={0.85,0.95,1.05,1.15,1.20},
 scaled ticks=false,axis lines=left,grid=major,grid style={gray!15},
 tick label style={font=\footnotesize},label style={font=\small},
 title style={font=\small},xlabel={Dimensionless progression $s$},
 ylabel={Flow divided by $G_*$},title={(b) A hypothetical net-energy peak},
 legend style={at={(0.03,0.97)},anchor=north west,draw=none,
 fill=white,font=\footnotesize,cells={anchor=west}}]
\addplot[blue!65!black,very thick,domain=0:4,samples=180] {exp(0.04*x)};
\addlegendentry{Gross: $G/G_*$}
\addplot[red!70!black,very thick,dashed,domain=0:4,samples=180]
 {exp(0.04*x)*(1-exp(0.4*x)/20)};
\addlegendentry{Net: $N/G_*$}
\draw[gray,densely dotted] (axis cs:1.4945925,0.85)--(axis cs:1.4945925,0.96510);
\addplot[only marks,mark=*,mark size=2pt,red!70!black]
 coordinates {(1.4945925,0.96510)};
\node[font=\footnotesize,anchor=south,fill=white,inner sep=1pt]
 at (axis cs:1.7,0.977) {$s_*\simeq1.495$};
\end{axis}
\end{tikzpicture}

% END embedded figure: energy-peak
}
\caption{Analytical net-energy schematics. (a) The retained fraction $N/G=1-1/R$ changes smoothly with EROI. (b) Growing gross flow can coexist with falling net flow when return declines sufficiently fast. The stated exponential example peaks at $s_*\simeq1.495$; it is not a historical estimate.}\label{fig:schematic}
\end{figure*}
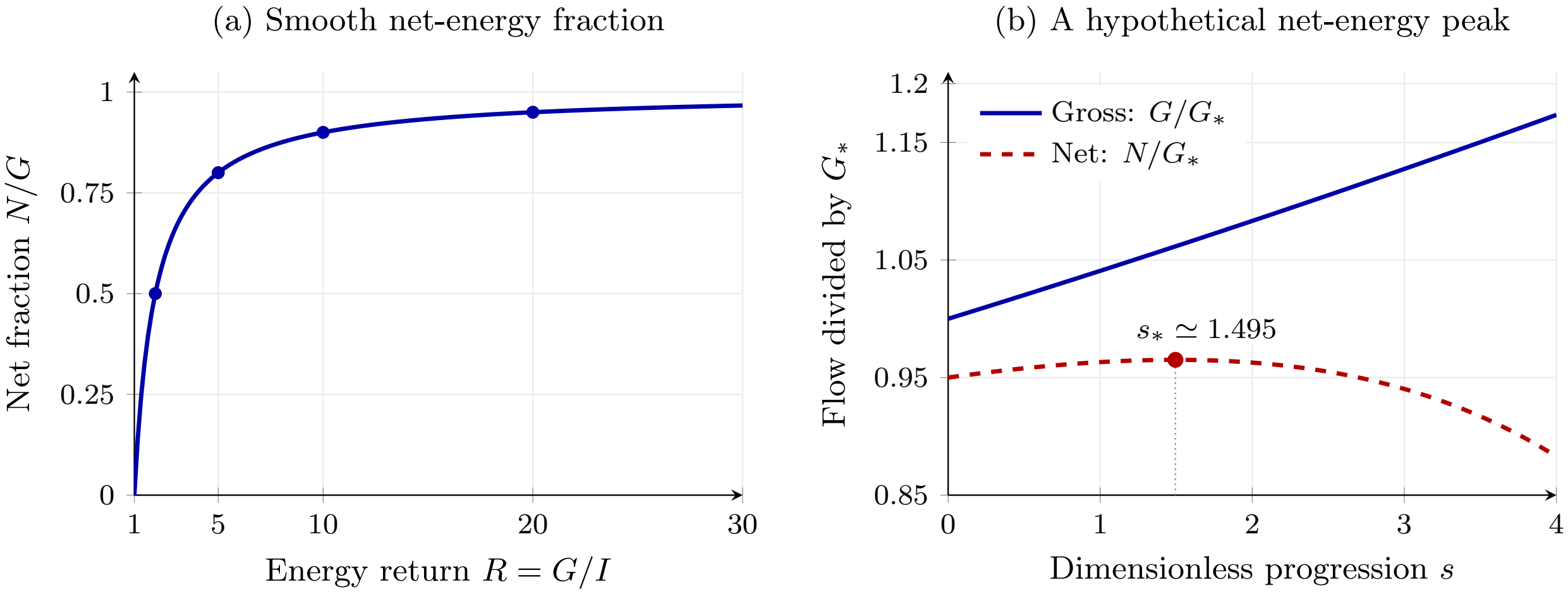

\subsection{Physical accounting and the conditional oil proxy}
Energy return on investment (EROI), $R$, is returned energy divided by invested energy. For consistently defined flows,
\begin{equation}
 R=G/I,\qquad I=G/R,\qquad N=G-I=G(1-1/R).
 \label{eq:net}
\end{equation}
$G,I,N$ denote gross returned, invested, and net energy under a consistently specified accounting boundary. For additive component outputs and allocated inputs, $1/R=\sum_i w_i/R_i$, where $w_i=G_i/\sum_jG_j$. Aggregate EROI is thus an output-energy-weighted harmonic mean; barrel-weighted averages of the ratios are inappropriate. Joint oil-and-gas extraction requires allocation of shared inputs.

Court and Fizaine reconstruct annual fossil-fuel returns through 2012 using a price-based method \citep{courtFizaine2017}. Hall, Lambert, and Balogh review declining returns and their societal implications, including the possibility that joint oil-and-gas results mask lower oil returns \citep{hallLambertBalogh2014}. Societal minimum-return estimates concern needs beyond extraction; they do not mark a singularity in Eq.~\eqref{eq:net}. We use these studies to compare accounting choices, while retaining a single return series for the historical calculation.

We use Aramendia and colleagues' annual primary-stage oil-and-gas returns for 1971--2020, including direct and indirect requirements \citep{aramendia2024,aramendiaData}. The exact \texttt{global\_erois.csv} selection is world (\texttt{WRLD}), \texttt{Oil and gas products}, \texttt{Primary}, and indirect energy \texttt{Included}. No world oil-only primary-stage row is available; oil-specific rows cover later stages. Applying the joint return to oil gives
\begin{equation}
 \widetilde i_y^{\rm oil}=g_y^{\rm std}/R_y^{OG},\qquad
 \widetilde n_y^{\rm oil}=g_y^{\rm std}-\widetilde i_y^{\rm oil}.
 \label{eq:proxy}
\end{equation}
The superscript $OG$ denotes joint oil and gas. We call $\widetilde n_y^{\rm oil}$ the \emph{net-equivalent proxy}. Its baseline allocation assigns oil the joint system's input energy per unit of output energy. Assigning higher input energy per unit of oil output lowers the adjusted equivalent; assigning less raises it. The source includes indirect supply-chain requirements, uses energy inputs measured at the final stage, and omits capital-formation energy. These are annual-flow, primary-stage returns. Later-stage ratios cannot be inserted into this primary-output calculation; boundary differences across energy-return studies matter \citep{brockway2019,brandt2015}.

The calculation ends at extraction. It does not subtract refining, distribution, or end-use conversion losses.

Table~\ref{tab:investment} displays the subtraction and the direct-only alternative. Joint EROI falls from 41.99 in 1971 to 20.90 in 2007, then stays near 19--22 through 2020. The assumed input deduction rises from 2.38\% in 1971 to 4.79\% in 2020, with annual reversals. Across the full series the retained fraction remains approximately 94.8--97.6\%. The return adjustment lowers the level and modestly reduces growth; it does not turn the long-run rise into a decline. Gross and net-equivalent daily rates both attain their common-window maximum in 2018.

\begin{table}[tb]\centering\small\setlength{\tabcolsep}{2.8pt}
\caption{Investment subtraction and input coverage. Energy columns are standardized equivalents in EJ/day. Direct-only excludes indirect requirements.}\label{tab:investment}
\begin{ruledtabular}\begin{tabular}{rrrrrr}
Year & \shortstack{Gross\\equiv.} & \shortstack{Joint\\EROI} & Deduction & \shortstack{Net incl.\\indirect} & \shortstack{Direct-only\\net}\\
1971 & 0.28604 & 41.99 & 0.00681 & 0.27922 & 0.28095 \\
2005 & 0.45097 & 21.93 & 0.02056 & 0.43040 & 0.43320 \\
2013 & 0.47303 & 19.19 & 0.02465 & 0.44838 & 0.45221 \\
2018 & 0.51502 & 21.03 & 0.02449 & 0.49053 & 0.49364 \\
2019 & 0.51463 & 21.01 & 0.02450 & 0.49013 & 0.49324 \\
2020 & 0.47933 & 20.86 & 0.02298 & 0.45635 & 0.45925 \\
\end{tabular}\end{ruledtabular}\end{table}

\subsection{How fast must returns fall?}
For differentiable positive gross flow and $R>1$,
\begin{equation}
 \frac{\dot N}{N}=\frac{\dot G}{G}+\frac{\dot R}{R(R-1)}.
 \label{eq:netgrowth}
\end{equation}
This follows by differentiating $\ln N=\ln G+\ln(R-1)-\ln R$. If gross energy is increasing and EROI is declining, net energy falls only when
\begin{equation}
 -\frac{\dot R}{R}>(R-1)\frac{\dot G}{G}.
 \label{eq:criterion}
\end{equation}
In plain terms, the fractional loss rate of EROI must exceed $(R-1)$ times the gross growth rate. At $R\simeq21$, it must exceed approximately twenty times that rate. Since $d(N/G)/dR=1/R^2$, the same absolute fall in $R$ removes a larger fraction of gross energy at lower returns. The equation has no singular threshold for $R>1$.

Between 2005 and 2019, joint EROI falls 4.21\% while the daily gross equivalent rises 14.12\%. Over the same interval, the daily net-equivalent proxy rises 13.88\%. The return decline reduces the gain but does not reverse it.

\subsection{Two analytical schematics}
Figure~\ref{fig:schematic}(a) shows the net fraction as a function of return; panel~(b) illustrates a net-energy maximum alongside growing gross output. The example uses a dimensionless progression $s$,
\begin{equation}
 G(s)=G_*e^{gs},\qquad R(s)=R_*e^{-ks},
\end{equation}
with $g,k>0$ and $R>1$. Its stationary point is
\begin{equation}
 s_*=\frac{1}{k}\ln\!\left(\frac{gR_*}{g+k}\right),\qquad
 R(s_*)=1+k/g.
\end{equation}
For $s\ge0$, an interior maximum occurs only if $R_*>1+k/g$. For $g=0.04$, $k=0.40$, and $R_*=20$, the strict maximum occurs at $s_*=1.495$ and $R=11$. Here $k/g=10$ and return falls to about 4.04 by $s=4$. This strong decline illustrates the mechanism; it is not a calibration to the observed return series. Delannoy and colleagues likewise model future net energy using assumed production paths and EROI scenarios \citep{delannoy2021}.

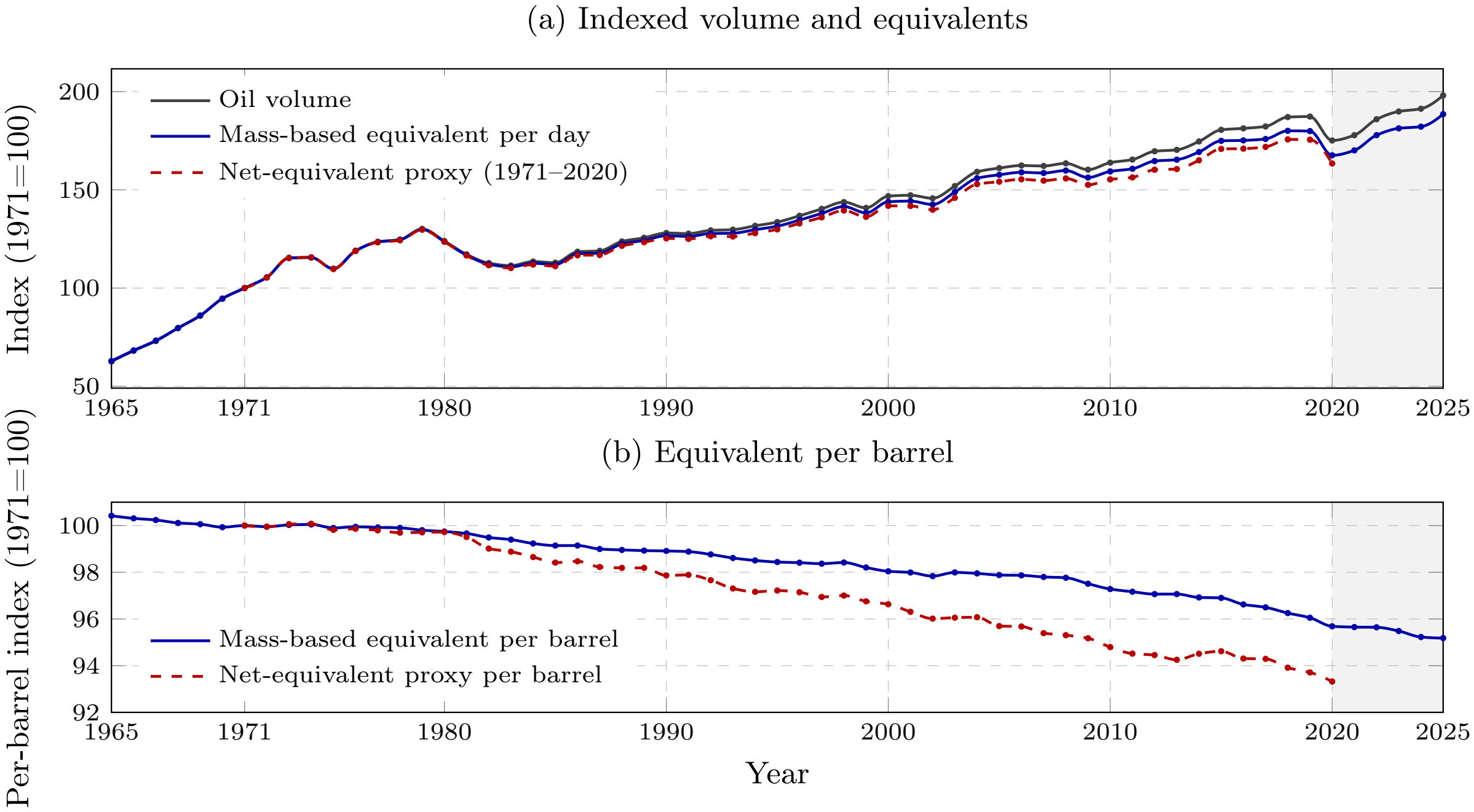
\begin{figure*}[!t]\centering
\resizebox{0.93\linewidth}{!}{% BEGIN embedded figure: world-relative
% Requires pgfplots; data file is evaluated PCHIP, not additional observations.
\begin{tikzpicture}
\pgfplotsset{set layers=standard}
\begin{axis}[name=upper,width=15cm,height=4.8cm,xmin=1965,xmax=2025,
xtick={1965,1971,1980,1990,2000,2010,2020,2025},
xticklabel style={/pgf/number format/1000 sep={}},
scaled ticks=false,unbounded coords=jump,axis lines=box,axis line style={line width=0.4pt},
grid=major,grid style={draw=gray!55,dashed,line width=0.2pt},tick label style={font=\scriptsize},
label style={font=\small},title style={font=\small},
legend style={draw=none,fill=white,font=\scriptsize,cells={anchor=west}},
ylabel={Index (1971=100)},title={(a) Indexed volume and equivalents},
legend style={at={(0.02,0.98)},anchor=north west}]
\begin{pgfonlayer}{axis background}
\path[fill=gray!10] (rel axis cs:0.916666667,0) rectangle (rel axis cs:1,1);
\end{pgfonlayer}
\addplot[black!75,thick] table[x=year,y=oilidx]{\SvozilOilSeries};
\addplot[only marks,mark=*,mark size=0.7pt,forget plot,black!75] table[x=year,y=oilidx]{\SvozilOilAnnual};
\addlegendentry{Oil volume}
\addplot[blue!65!black,thick] table[x=year,y=grossidx]{\SvozilOilSeries};
\addplot[only marks,mark=*,mark size=0.7pt,forget plot,blue!65!black] table[x=year,y=grossidx]{\SvozilOilAnnual};
\addlegendentry{Mass-based equivalent per day}
\addplot[red!70!black,dashed,thick] table[x=year,y=netidx]{\SvozilOilSeries};
\addplot[only marks,mark=*,mark size=0.7pt,forget plot,red!70!black] table[x=year,y=netidx]{\SvozilOilAnnual};
\addlegendentry{Net-equivalent proxy (1971--2020)}
\end{axis}
\begin{axis}[name=lower,at={(upper.south west)},anchor=north west,yshift=-1.15cm,
width=15cm,height=4.8cm,xmin=1965,xmax=2025,
xtick={1965,1971,1980,1990,2000,2010,2020,2025},
xticklabel style={/pgf/number format/1000 sep={}},
scaled ticks=false,unbounded coords=jump,axis lines=box,axis line style={line width=0.4pt},
grid=major,grid style={draw=gray!55,dashed,line width=0.2pt},tick label style={font=\scriptsize},
label style={font=\small},title style={font=\small},
legend style={draw=none,fill=white,font=\scriptsize,cells={anchor=west}},height=3.7cm,ymin=92,ymax=101,ytick={92,94,96,98,100},xlabel={Year},ylabel={Per-barrel index (1971=100)},
title={(b) Equivalent per barrel},legend style={at={(0.02,0.05)},anchor=south west}]
\begin{pgfonlayer}{axis background}
\path[fill=gray!10] (rel axis cs:0.916666667,0) rectangle (rel axis cs:1,1);
\end{pgfonlayer}
\addplot[blue!65!black,thick] table[x=year,y=grossbblidx]{\SvozilOilSeries};
\addplot[only marks,mark=*,mark size=0.7pt,forget plot,blue!65!black] table[x=year,y=grossbblidx]{\SvozilOilAnnual};
\addlegendentry{Mass-based equivalent per barrel}
\addplot[red!70!black,dashed,thick] table[x=year,y=netbblidx]{\SvozilOilSeries};
\addplot[only marks,mark=*,mark size=0.7pt,forget plot,red!70!black] table[x=year,y=netbblidx]{\SvozilOilAnnual};
\addlegendentry{Net-equivalent proxy per barrel}
\end{axis}
% Reserve the complete two-panel extent, including lower-axis labels.
\path ([xshift=-1.7cm,yshift=-1.3cm]lower.south west) -- ([xshift=0.3cm,yshift=0.9cm]upper.north east);
\end{tikzpicture}

% END embedded figure: world-relative
}
\par\vspace{18pt}\caption{World oil volume and standardized equivalents (EI 2026; 1971=100). (a) Daily totals, each indexed to its own 1971 value. (b) Per-barrel equivalents, similarly indexed. The net proxy uses Eq.~\eqref{eq:proxy} and joint oil-and-gas returns. Gray shading marks 2021--2025, for which returns are unavailable. Dots show annual values; curves are PCHIP interpolation.}\label{fig:relative}
\end{figure*}

\section{Historical comparisons and missing-year thresholds}
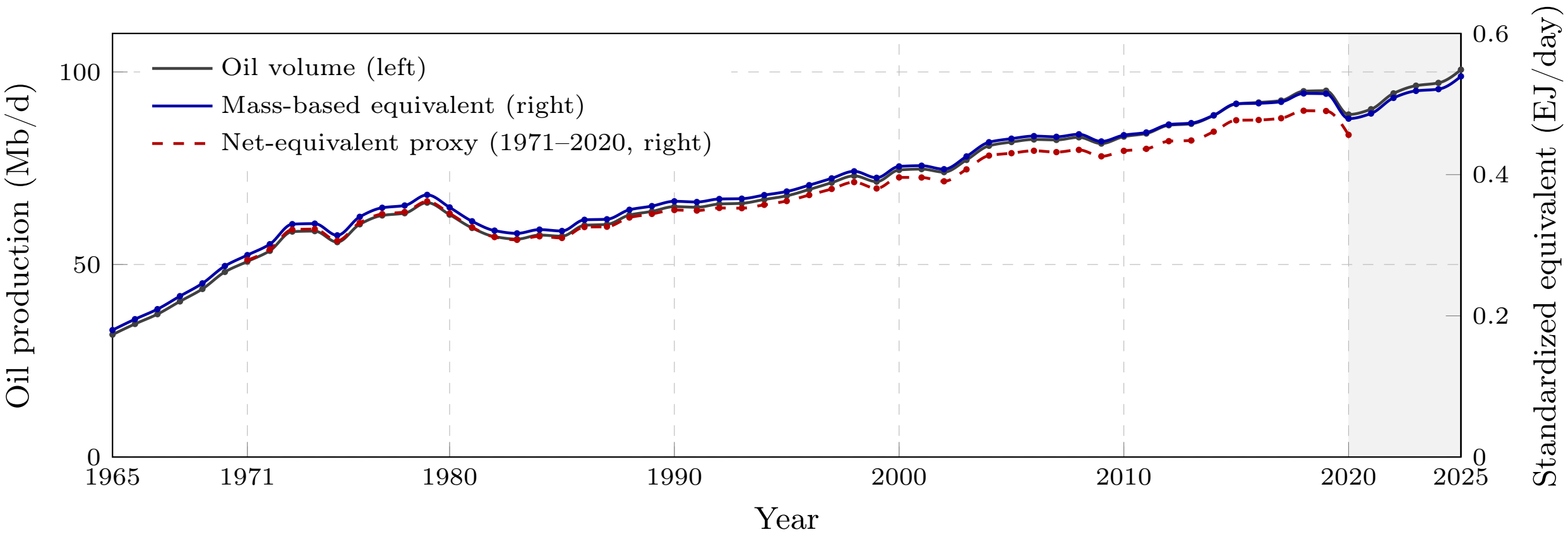
\begin{figure*}[!t]\centering
\resizebox{0.93\linewidth}{!}{% BEGIN embedded figure: world-absolute
% Both y axes begin at zero. Relative scaling is arbitrary, not a conversion.
\begin{tikzpicture}
\pgfplotsset{set layers=standard}
\begin{axis}[name=absolute,width=15cm,height=5.8cm,xmin=1965,xmax=2025,
xtick={1965,1971,1980,1990,2000,2010,2020,2025},
xticklabel style={/pgf/number format/1000 sep={}},
scaled ticks=false,unbounded coords=jump,axis lines=box,axis line style={solid,line width=0.4pt},
grid=major,grid style={draw=gray!55,dashed,line width=0.2pt},tick label style={font=\scriptsize},
label style={font=\small},title style={font=\small},
legend style={draw=none,fill=white,font=\scriptsize,cells={anchor=west}},height=5.8cm,
ymin=0,ymax=110,ytick pos=left,xtick pos=bottom,
xlabel={Year},ylabel={Oil production (Mb/d)},
legend style={at={(0.02,0.98)},anchor=north west}]
\begin{pgfonlayer}{axis background}
\path[fill=gray!10] (rel axis cs:0.916666667,0) rectangle (rel axis cs:1,1);
\end{pgfonlayer}
\addplot[black!75,thick] table[x=year,y=oil]{\SvozilOilSeries};
\addplot[only marks,mark=*,mark size=0.7pt,forget plot,black!75] table[x=year,y=oil]{\SvozilOilAnnual};
\addlegendentry{Oil volume (left)}
\addlegendimage{blue!65!black,thick}\addlegendentry{Mass-based equivalent (right)}
\addlegendimage{red!70!black,dashed,thick}\addlegendentry{Net-equivalent proxy (1971--2020, right)}
\end{axis}
\begin{axis}[at={(absolute.south west)},anchor=south west,
width=15cm,height=5.8cm,xmin=1965,xmax=2025,
xtick={1965,1971,1980,1990,2000,2010,2020,2025},
xticklabel style={/pgf/number format/1000 sep={}},
scaled ticks=false,unbounded coords=jump,axis line style={solid,line width=0.4pt},
grid=major,grid style={draw=gray!55,dashed,line width=0.2pt},tick label style={font=\scriptsize},
label style={font=\small},title style={font=\small},
legend style={draw=none,fill=white,font=\scriptsize,cells={anchor=west}},height=5.8cm,ymin=0,ymax=0.60,
axis y line*=right,axis x line=none,ytick pos=right,grid=none,
ylabel={Standardized equivalent (EJ/day)}]
\addplot[blue!65!black,thick] table[x=year,y=gross]{\SvozilOilSeries};
\addplot[only marks,mark=*,mark size=0.7pt,forget plot,blue!65!black] table[x=year,y=gross]{\SvozilOilAnnual};
\addplot[red!70!black,dashed,thick] table[x=year,y=net]{\SvozilOilSeries};
\addplot[only marks,mark=*,mark size=0.7pt,forget plot,red!70!black] table[x=year,y=net]{\SvozilOilAnnual};
\end{axis}
\end{tikzpicture}

% END embedded figure: world-absolute
}
\caption{Absolute daily rates. Volume uses the left axis; standardized equivalents use the right. Both axes begin at zero, with a display ratio of 5.45~GJ per barrel that is not a measured heating value. The gap between energy curves is the investment deduction. Crossings of the volume and energy curves have no physical equality interpretation. The net proxy ends in 2020.}\label{fig:absolute}
\end{figure*}

Figure~\ref{fig:relative} compares indexed daily totals and per-barrel equivalents, while Fig.~\ref{fig:absolute} displays the corresponding absolute daily rates. From 1971 to 2025, volume rises 98.07\% and the daily gross equivalent 88.52\%. The standardized equivalent per barrel falls 4.82\%. Over 1971--2020, the net-equivalent proxy grows 63.44\%, compared with 67.58\% for the gross equivalent. Growth in volume has outweighed the per-barrel decline over these intervals. The series also contain contractions, including 1979--1983 and the 2020 pandemic downturn.

The daily net-equivalent proxy reaches 0.49053~EJ/day in 2018 and 0.49013 in 2019, only 0.082\% apart. A downward revision of roughly 0.082\% to the 2018 estimate alone could reverse their order. Moreover, this is a maximum in a proxy based on joint oil-and-gas returns, not a measured oil-only net-energy peak.

\subsection{A quantitative test of the missing years}
For a later year $y$ with a gross equivalent but no published return, the net-equivalent proxy exceeds its 2018 daily value if and only if
\begin{equation}
 R_y^{OG}>R_y^*\equiv
 \left(1-\frac{\widetilde n_{2018}^{\rm oil}}{g_y^{\rm std}}\right)^{-1},
 \label{eq:threshold}
\end{equation}
provided $g_y^{\rm std}>\widetilde n_{2018}^{\rm oil}$. Applying the 2026 production series gives $R_{2024}^*=17.06$ and $R_{2025}^*=11.07$. Equality gives the same daily net proxy; a higher return gives a higher proxy.

To keep the 2025 proxy at or below its 2018 value, the joint return must fall to 11.07 or below, compared with 20.86 in 2020. This is about 47\% below the 2020 value and below every published value in 2005--2020. As a reference scenario, holding the 2020 return constant gives a 2025 proxy of 0.51339~EJ/day, 4.66\% above 2018. For 2018 to remain the proxy's maximum through 2025, input energy per unit of output must therefore increase substantially.

The threshold also depends on the 2018 benchmark. Holding the gross-equivalent ratio fixed, hypothetical 2018 returns of 6 or 8 give 2025 break-even returns of 4.90 or 6.09, respectively. A study using a different accounting boundary must recalculate the output series and both years' inputs before applying this comparison.

\subsection{Sensitivity to the oil allocation}
Let $\alpha_y$ multiply the joint input/output intensity assigned to oil. The baseline has $\alpha_y=1$; values above one represent higher oil intensity. Then
\begin{equation}
 \widetilde n_y(\alpha_y)=g_y^{\rm std}
 \left(1-\frac{\alpha_y}{R_y^{OG}}\right).
 \label{eq:allocation}
\end{equation}
For $0<\alpha_y<R_y^{OG}$ the adjusted equivalent is positive. For a constant $\alpha$ in both comparison years, recompute the 2018 benchmark consistently. When $g_y^{\rm std}>\widetilde n_{2018}(\alpha)$, the proxy exceeds that benchmark if the joint return exceeds
\begin{equation}
 R_y^*(\alpha)=\frac{\alpha}
 {1-\widetilde n_{2018}(\alpha)/g_y^{\rm std}}.
 \label{eq:allocationthreshold}
\end{equation}
For 2025, constant multipliers $\alpha=0.75$, $1$, and $1.25$ give thresholds of 9.50, 11.07, and 12.29. All three thresholds lie below the published 2005--2020 joint-return range. These multipliers are stress tests rather than estimated shares or an uncertainty interval. A time-varying multiplier can change the outcome and requires evidence on oil-specific intensity. Full joint-system reconciliation also requires gas output and consistent allocation of shared inputs.

\subsection{Production per person}
\begin{figure}[!tb]\centering
\resizebox{\linewidth}{!}{% BEGIN embedded figure: world-per-capita
\begin{tikzpicture}
\pgfplotsset{set layers=standard}
\begin{axis}[name=percapita,width=7.0cm,height=5.4cm,xmin=1965,xmax=2025,
xtick={1965,1980,2000,2025},
xticklabel style={/pgf/number format/1000 sep={}},
scaled ticks=false,unbounded coords=jump,axis lines=box,axis line style={solid,line width=0.4pt},
grid=major,grid style={draw=gray!55,dashed,line width=0.2pt},tick label style={font=\scriptsize},
label style={font=\small},legend style={draw=none,fill=white,font=\scriptsize,cells={anchor=west},at={(0.98,0.10)},anchor=south east},
ymin=0,ymax=0.0183333333333,ytick={0,0.005,0.010,0.015},
yticklabel style={/pgf/number format/fixed,/pgf/number format/precision=3,/pgf/number format/fixed zerofill},
ytick pos=left,xtick pos=bottom,xlabel={Year},ylabel={bbl per person per day}]
\begin{pgfonlayer}{axis background}
\path[fill=gray!10] (rel axis cs:0.916666667,0) rectangle (rel axis cs:1,1);
\end{pgfonlayer}
\addplot[black!75,thick,mark=*,mark size=0.55pt] table[x=year,y=oilpc]{\SvozilOilPerCapita};
\addlegendentry{Oil volume (left)}
\addlegendimage{blue!65!black,thick}\addlegendentry{Gross equivalent (right)}
\addlegendimage{red!70!black,dashed,thick}\addlegendentry{Net proxy (to 2020, right)}
\end{axis}
\begin{axis}[at={(percapita.south west)},anchor=south west,
width=7.0cm,height=5.4cm,xmin=1965,xmax=2025,
xtick={1965,1980,2000,2025},
xticklabel style={/pgf/number format/1000 sep={}},
scaled ticks=false,unbounded coords=jump,axis line style={solid,line width=0.4pt},
tick label style={font=\scriptsize},label style={font=\small},
ymin=0,ymax=100,ytick={0,20,40,60,80,100},
axis y line*=right,axis x line=none,ytick pos=right,grid=none,
ylabel={Equivalent (MJ per person per day)}]
\addplot[blue!65!black,thick,mark=*,mark size=0.55pt] table[x=year,y=grosspc]{\SvozilOilPerCapita};
\addplot[red!70!black,dashed,thick,mark=*,mark size=0.55pt] table[x=year,y=netpc]{\SvozilOilPerCapita};
\end{axis}
\end{tikzpicture}
% END embedded figure: world-per-capita
}
\caption{Per-capita quotients of Fig.~\ref{fig:absolute}, using UN WPP 2024 population; 2024--2025 use the medium projection. Points are annual quotients, joined by line segments. Shading marks unavailable returns after 2020. Both axes start at zero with Fig.~\ref{fig:absolute}'s display scaling. These are worldwide production averages, not individual consumption or equal access.}\label{fig:percapita}
\end{figure}
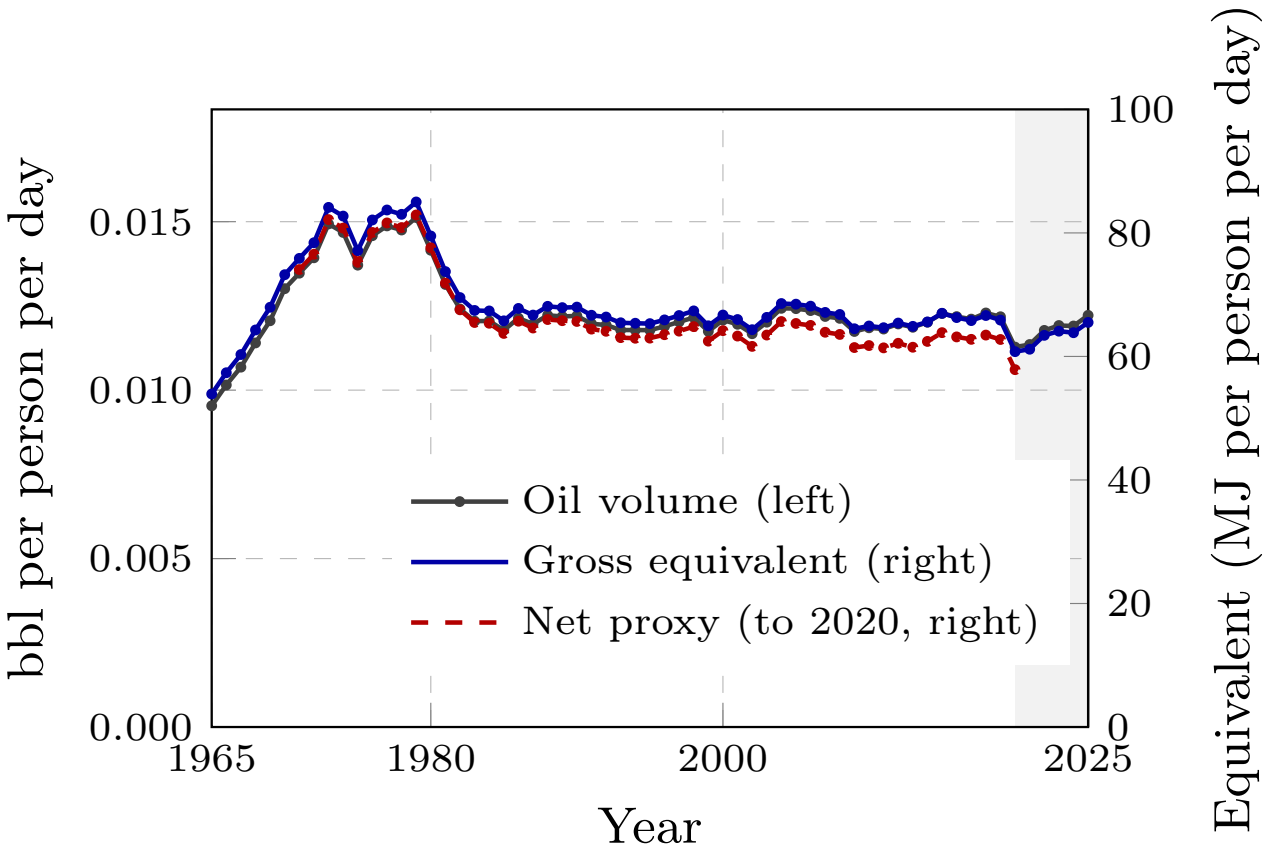

Figure~\ref{fig:percapita} divides the daily series in Fig.~\ref{fig:absolute} by United Nations (UN) World Population Prospects (WPP) 2024 midyear population $P_y$, using estimates through 2023 and the medium projection for 2024--2025 \citep{unwpp2024oil}. With $P_y$ in persons, $10^6q_y/P_y$ gives barrels per person per day, while $10^{12}g_y^{\rm std}/P_y$ and $10^{12}\widetilde n_y^{\rm oil}/P_y$ give gross and net equivalents in megajoules (MJ) per person per day.

All three per-capita series attain their available-period maximum in 1979. In 2025, volume is 0.01222 barrels per person per day and the gross equivalent is 65.51~MJ per person per day, respectively 19.20\% and 22.94\% below their 1979 levels. The net-equivalent proxy remains unavailable after 2020. Thus the record global totals in 2025 do not imply record production per person.

\section{The 2026 supply shock and the historical cutoff}
The annual production table ends in 2025, before the 2026 Gulf war. It includes production during the Russia--Ukraine conflict, without separating the conflict's effects from other influences.

The IEA's October 2026 report documents disrupted Gulf flows and damage affecting Russian refining and exports \citep{ieaOctober2026}; September had already reported continuing Gulf shut-ins and reduced Russian product exports \citep{ieaSeptember2026}. These reports describe monthly disruptions and near-term forecasts. They supply neither a complete 2026 annual mass series nor matching annual returns, so they are not added to the figures.

War can interrupt production and deliveries while recoverable resources remain. Such a contraction does not by itself demonstrate that depletion or rising extraction-energy requirements have caused a lasting decline. Establishing that claim requires separating those effects from war, policy, and demand. The 2025 record establishes what was produced before the 2026 disruptions; it does not predict future growth or reliable access to supply.

\section{Conclusions}
World oil output reaches new highs in 2025 in both barrels and reported mass expressed as a standardized energy equivalent. Compared with 2018, daily volume rises 5.88\% and the equivalent 4.70\%. Total daily energy equivalent has therefore grown more slowly than barrel volume while reaching a new record. It exceeds every earlier year's daily rate in the 1965--2025 series, ruling out a pre-2025 global maximum in that series. Figure~\ref{fig:percapita} shows a different result per person: the 2025 volume and gross-equivalent rates remain below their 1979 maxima.

NGLs account for a growing share of reported oil volume. Because energy per barrel depends on both mass and heating value, the NGL share alone cannot determine the chemical-energy trend. Reversing the 2025--2018 chemical-energy ranking would require a fall exceeding 4.49\% in mean heating value per tonne; the observed volume and mass relationship does not demonstrate that condition.

Declining EROI is likewise insufficient by itself to establish falling net output. With the selected primary-stage return and proportional oil allocation, the 2025 net-equivalent proxy exceeds its 2018 maximum whenever the missing return exceeds 11.07. Keeping the 2025 proxy at or below 2018 requires a return about 47\% below the 2020 value. Constant allocation multipliers from 0.75 to 1.25 give thresholds of 9.50--12.29, all below the published 2005--2020 range.

Testing a chemical-energy peak requires global heating values and documented mass--volume conversions. Testing an oil-only net-energy peak also requires updated oil-specific inputs under a consistent accounting boundary. A claim of an earlier peak must explain how those factors outweigh the observed increase in reported production.

\onecolumngrid
\par\medskip\begingroup\footnotesize
\noindent\textbf{Acknowledgments.}
OpenAI Codex assisted with editorial revision, numerical cross-checks, and LaTeX layout. The author is responsible for verification and the final content.

This research was funded in whole or in part by the \textit{Austrian Science Fund (FWF)} [Grant \href{https://doi.org/10.55776/PIN5424624}{digital object identifier (DOI): 10.55776/PIN5424624}].
The author acknowledges TU Wien Bibliothek for financial support through its Open Access Funding Programme.
\par\medskip

\noindent\textbf{Data availability.}
The accompanying archive includes the complete 1965--2025 table compiled from the source data, a formula-based workbook, original EI source files, the published energy-return extract, editable TikZ figures, processing programs, a source manifest, and the source-reconciliation record documenting the CSV/Excel checks and national mass--volume ratios. The per-capita supplement retains the selected UN population rows, their source checksum, and the quotient calculations. Years without return data have no calculated net-equivalent proxy. Source inputs are separated from calculated equivalents and sensitivity scenarios.

\par\endgroup
\par\noindent\begin{minipage}{\textwidth}
\par\medskip\noindent\textbf{Abbreviations and notation.}\par\smallskip
\begingroup\footnotesize
\noindent\textbf{Energy and methods.} \textbf{EROI}: energy return on investment; \textbf{NGL, NGLs}: natural gas liquids; \textbf{LPG}: liquefied petroleum gas; \textbf{HHV}: higher heating value; \textbf{LHV}: lower heating value; \textbf{PCHIP}: piecewise cubic Hermite interpolating polynomial; \textbf{WPP}: World Population Prospects.

\noindent\textbf{Organizations.} \textbf{UN}: United Nations; \textbf{EI}: Energy Institute; \textbf{IEA}: International Energy Agency; \textbf{EIA}: United States Energy Information Administration; \textbf{FWF}: Austrian Science Fund (Fonds zur F\"orderung der wissenschaftlichen Forschung); \textbf{TU}: Technische Universit\"at (as in TU Wien).

\noindent\textbf{Data and identifiers.} \textbf{CSV}: comma-separated values; \textbf{DOI}: digital object identifier; \textbf{CC BY}: Creative Commons Attribution; \textbf{WRLD}: world identifier in the energy-return dataset.

\noindent\textbf{Units.} \textbf{Btu}: British thermal unit; \textbf{MJ}: megajoule ($10^6$ joules); \textbf{GJ}: gigajoule ($10^9$ joules); \textbf{EJ}: exajoule ($10^{18}$ joules); \textbf{Mt}: million metric tonnes; \textbf{t}: metric tonne (1000 kilograms); \textbf{Mb/d} and \textbf{kb/d}: million and thousand barrels per day; \textbf{bbl}: barrel (42 United States gallons); \textbf{d}: day; \textbf{toe}: tonne of oil equivalent (41.868~GJ).

\noindent\textbf{Symbols.} $G,I,N,R$: gross returned energy, invested energy, net energy, and EROI; $G_y^{\rm std},g_y^{\rm std}$: annual and daily standardized equivalents; $\widetilde i_y^{\rm oil},\widetilde n_y^{\rm oil}$: daily oil investment deduction and net proxy; $R_y^{OG},R_y^*$: joint primary return and break-even return ($OG$ denotes oil and gas); $k_y,k_0,\alpha_y$: actual mean heating value per tonne, imposed conversion, and oil-intensity multiplier; $M_y,q_y,D_y$: annual mass, daily volume, and days in year $y$; $h_y^{\rm std}$: equivalent per barrel; $P_y$: midyear world population in persons.
\par\endgroup
\end{minipage}\par\medskip

\twocolumngrid
\bibliography{svozil,2026-oil-energy-population}

% Keep the appendix heading and all 61 annual rows together on one full page.
% All other figures and tables flow using REVTeX's float mechanism.
\onecolumngrid
\noindent\begin{minipage}{\textwidth}
\appendix
\section{Complete annual production and standardized-equivalent table}\label{app:annual}
All production inputs use EI 2026. Energy quantities assign 41.868~GJ per reported tonne. Returns are joint primary-stage oil-and-gas EROI including indirect requirements; the oil proxy assumes the joint intensity and omits capital energy. A dash marks an unavailable return or net proxy. Display precision does not represent measurement uncertainty.

\par\medskip
\begingroup\centering\footnotesize
\makeatletter\def\@captype{table}\makeatother
\caption{Annual world oil accounting, 1965--2025. Volume: Mb/d; mass: Mt; annual equivalent: EJ; daily equivalents: EJ/day; per-barrel equivalent: GJ/bbl.}\label{tab:annual}
\renewcommand{\arraystretch}{0.94}
\setlength{\tabcolsep}{5pt}
\begin{ruledtabular}\begin{tabular}{rrrrrrrrr}
Year & Volume & Mass & Annual equiv. & Daily equiv. & EROI & Daily net proxy & Gross/bbl & NGL (\%)\\
1965 & 31.792 & 1567.59 & 65.63 & 0.17981 & -- & -- & 5.656 & 4.40 \\
1966 & 34.561 & 1702.22 & 71.27 & 0.19526 & -- & -- & 5.650 & 4.34 \\
1967 & 37.104 & 1826.18 & 76.46 & 0.20948 & -- & -- & 5.646 & 4.43 \\
1968 & 40.418 & 1992.26 & 83.41 & 0.22790 & -- & -- & 5.639 & 4.40 \\
1969 & 43.649 & 2144.48 & 89.79 & 0.24599 & -- & -- & 5.636 & 4.37 \\
1970 & 48.075 & 2358.89 & 98.76 & 0.27058 & -- & -- & 5.628 & 4.67 \\
1971 & 50.785 & 2493.62 & 104.40 & 0.28604 & 41.99 & 0.27922 & 5.632 & 4.58 \\
1972 & 53.554 & 2635.42 & 110.34 & 0.30148 & 42.03 & 0.29430 & 5.629 & 4.67 \\
1973 & 58.552 & 2875.76 & 120.40 & 0.32987 & 42.54 & 0.32212 & 5.634 & 4.47 \\
1974 & 58.671 & 2882.17 & 120.67 & 0.33061 & 42.53 & 0.32283 & 5.635 & 4.49 \\
1975 & 55.811 & 2737.56 & 114.62 & 0.31402 & 40.66 & 0.30629 & 5.626 & 4.69 \\
1976 & 60.440 & 2974.27 & 124.53 & 0.34024 & 40.55 & 0.33185 & 5.629 & 4.38 \\
1977 & 62.740 & 3078.15 & 128.88 & 0.35308 & 39.97 & 0.34425 & 5.628 & 4.31 \\
1978 & 63.322 & 3106.12 & 130.05 & 0.35629 & 38.71 & 0.34709 & 5.627 & 4.34 \\
1979 & 66.067 & 3237.58 & 135.55 & 0.37137 & 40.43 & 0.36219 & 5.621 & 4.48 \\
1980 & 62.942 & 3091.11 & 129.42 & 0.35360 & 41.60 & 0.34510 & 5.618 & 4.78 \\
1981 & 59.493 & 2911.29 & 121.89 & 0.33395 & 39.55 & 0.32550 & 5.613 & 5.44 \\
1982 & 57.238 & 2796.11 & 117.07 & 0.32073 & 35.10 & 0.31160 & 5.604 & 5.80 \\
1983 & 56.592 & 2762.04 & 115.64 & 0.31682 & 34.58 & 0.30766 & 5.598 & 5.79 \\
1984 & 57.640 & 2816.18 & 117.91 & 0.32215 & 33.86 & 0.31264 & 5.589 & 6.21 \\
1985 & 57.345 & 2791.55 & 116.88 & 0.32021 & 32.26 & 0.31028 & 5.584 & 6.36 \\
1986 & 60.176 & 2929.44 & 122.65 & 0.33603 & 32.83 & 0.32579 & 5.584 & 6.28 \\
1987 & 60.406 & 2936.21 & 122.93 & 0.33680 & 31.86 & 0.32623 & 5.576 & 6.67 \\
1988 & 62.840 & 3061.70 & 128.19 & 0.35024 & 31.86 & 0.33925 & 5.573 & 6.76 \\
1989 & 63.792 & 3098.67 & 129.73 & 0.35544 & 32.13 & 0.34438 & 5.572 & 6.61 \\
1990 & 65.022 & 3157.93 & 132.22 & 0.36224 & 29.27 & 0.34986 & 5.571 & 6.76 \\
1991 & 64.866 & 3149.42 & 131.86 & 0.36126 & 29.72 & 0.34911 & 5.569 & 7.00 \\
1992 & 65.704 & 3195.01 & 133.77 & 0.36549 & 28.80 & 0.35280 & 5.563 & 7.17 \\
1993 & 65.892 & 3190.47 & 133.58 & 0.36597 & 27.21 & 0.35252 & 5.554 & 7.49 \\
1994 & 66.877 & 3234.67 & 135.43 & 0.37104 & 26.93 & 0.35726 & 5.548 & 7.52 \\
1995 & 67.841 & 3279.06 & 137.29 & 0.37613 & 27.84 & 0.36262 & 5.544 & 7.67 \\
1996 & 69.478 & 3366.40 & 140.94 & 0.38509 & 27.50 & 0.37109 & 5.543 & 7.85 \\
1997 & 71.250 & 3441.38 & 144.08 & 0.39475 & 26.34 & 0.37976 & 5.540 & 7.95 \\
1998 & 73.014 & 3528.35 & 147.72 & 0.40473 & 26.42 & 0.38941 & 5.543 & 7.98 \\
1999 & 71.515 & 3448.38 & 144.38 & 0.39555 & 26.17 & 0.38044 & 5.531 & 8.45 \\
2000 & 74.553 & 3598.81 & 150.67 & 0.41168 & 26.41 & 0.39609 & 5.522 & 8.20 \\
2001 & 74.774 & 3597.76 & 150.63 & 0.41269 & 24.63 & 0.39593 & 5.519 & 8.39 \\
2002 & 73.990 & 3554.37 & 148.81 & 0.40771 & 23.82 & 0.39059 & 5.510 & 8.71 \\
2003 & 77.152 & 3712.22 & 155.42 & 0.42582 & 23.20 & 0.40746 & 5.519 & 8.23 \\
2004 & 80.829 & 3898.14 & 163.21 & 0.44592 & 23.52 & 0.42696 & 5.517 & 8.25 \\
2005 & 81.802 & 3931.47 & 164.60 & 0.45097 & 21.93 & 0.43040 & 5.513 & 8.35 \\
2006 & 82.469 & 3963.03 & 165.92 & 0.45459 & 21.89 & 0.43382 & 5.512 & 8.36 \\
2007 & 82.351 & 3954.53 & 165.57 & 0.45361 & 20.90 & 0.43191 & 5.508 & 8.46 \\
2008 & 83.029 & 3996.63 & 167.33 & 0.45719 & 20.67 & 0.43507 & 5.506 & 8.53 \\
2009 & 81.399 & 3897.26 & 163.17 & 0.44704 & 21.19 & 0.42595 & 5.492 & 9.13 \\
2010 & 83.211 & 3974.69 & 166.41 & 0.45592 & 20.50 & 0.43369 & 5.479 & 9.52 \\
2011 & 84.006 & 4007.89 & 167.80 & 0.45973 & 19.82 & 0.43654 & 5.473 & 10.00 \\
2012 & 86.155 & 4117.40 & 172.39 & 0.47100 & 19.97 & 0.44742 & 5.467 & 10.16 \\
2013 & 86.525 & 4123.81 & 172.66 & 0.47303 & 19.19 & 0.44838 & 5.467 & 10.21 \\
2014 & 88.689 & 4220.69 & 176.71 & 0.48414 & 20.79 & 0.46085 & 5.459 & 10.83 \\
2015 & 91.695 & 4362.81 & 182.66 & 0.50044 & 21.36 & 0.47702 & 5.458 & 10.93 \\
2016 & 92.076 & 4380.33 & 183.40 & 0.50108 & 21.18 & 0.47742 & 5.442 & 11.42 \\
2017 & 92.570 & 4386.12 & 183.64 & 0.50312 & 21.68 & 0.47991 & 5.435 & 11.64 \\
2018 & 95.001 & 4489.87 & 187.98 & 0.51502 & 21.03 & 0.49053 & 5.421 & 12.00 \\
2019 & 95.127 & 4486.47 & 187.84 & 0.51463 & 21.01 & 0.49013 & 5.410 & 12.51 \\
2020 & 88.943 & 4190.23 & 175.44 & 0.47933 & 20.86 & 0.45635 & 5.389 & 13.36 \\
2021 & 90.315 & 4241.79 & 177.60 & 0.48656 & -- & -- & 5.387 & 13.47 \\
2022 & 94.434 & 4434.82 & 185.68 & 0.50870 & -- & -- & 5.387 & 13.58 \\
2023 & 96.438 & 4521.34 & 189.30 & 0.51863 & -- & -- & 5.378 & 14.02 \\
2024 & 97.156 & 4555.21 & 190.72 & 0.52109 & -- & -- & 5.363 & 14.65 \\
2025 & 100.590 & 4701.08 & 196.82 & 0.53925 & -- & -- & 5.361 & 14.74 \\
\end{tabular}\end{ruledtabular}
\par\endgroup
\end{minipage}
\end{document}